\documentclass[11pt]{article}

\usepackage{float}
\usepackage{graphicx}
\usepackage{amsmath}
\RequirePackage{natbib}

\usepackage[]{hyperref} % Removes default colored boxes around links

\usepackage{amsfonts,amsthm,epsf,stackrel}
\usepackage{bbm}
\usepackage{amssymb}
\usepackage{color}
\usepackage{graphicx,subfigure}

\usepackage{algorithm}
\usepackage{algpseudocode}

\usepackage{setspace}

\usepackage[margin=2cm]{geometry}

\newcommand{\ignore}[1]{}

\newcommand{\dac}[1]{\textcolor{blue}{#1}}

\newcommand{\yrc}[1]{\textcolor{red}{#1}}

\newtheorem{proposition}{Proposition}

\begin{document}
\title{Information Borrowing by the Benjamini–Hochberg procedure in Basket Trials}
\author{David Azriel \and Yosef Rinott \and Martin Posch}
\maketitle
	
\begin{abstract}
Basket trials are multi-arm experiments that evaluate a common targeted therapy across multiple indications that share a biological characteristic. This setting often creates a scientific expectation that the treatment will be effective in many of the indications or ineffective in most of them, motivating procedures that borrow evidence across baskets to improve efficiency in small‑sample settings. Specifically, borrowing occurs when strong evidence of a positive treatment effect in a significant number of arms increases the likelihood that borderline arms will also be classified as positive, whereas weak evidence across many arms has the opposite effect.
Simon’s classic two‑stage design minimizes the required sample size under constraints on the significance level and power for testing a single hypothesis. We consider a generalization of Simon’s two-stage optimal design to the case of multiple correlated arms. We evaluate several multiple‑testing two-stage procedures and demonstrate that a design combining Simon’s approach with the Benjamini–Hochberg (BH)  multiple hypothesis testing
 procedure effectively borrows strength across arms while preserving the desired significance level and power. In the existing literature, borrowing strength is typically achieved through hierarchical Bayesian models that a priori impose correlations among the parameters representing the treatment's success probabilities across arms. Such procedures tend to require complex computations of posteriors, and for small samples, rely on the prior assumptions. Our frequentist approach provides a practical alternative to the design and analysis of basket trials that is well‑suited to the small sample sizes that commonly characterize basket trials.    
\end{abstract}

\section{Introduction}
	
\subsection{Basket trials}

Basket trials are multi‑arm clinical studies designed to assess the efficacy of a new drug or treatment across multiple diseases that share a common biological feature, for example, distinct cancer types that are associated with the same mutation or biomarker. In cancer basket trials, all enrolled patients receive the same targeted therapy regardless of the tissue of origin, provided their tumors exhibit the relevant molecular characteristic. The common characteristic induces the belief that the different arms in the experiment will exhibit similar outcomes; that is, the treatment will be either effective in most arms or ineffective in most arms. Throughout, we assume that responses between arms are statistically independent. 

Basket trials are especially valuable when the number of patients within each individual cancer type is small. Because the cancers are biologically similar, researchers can borrow information across groups, increasing statistical efficiency and allowing promising treatments to be tested and potentially approved more quickly than in traditional, single-arm cancer‑specific trials.
This design is particularly useful in Phase II studies, and for studying rare cancers or cancers with rare genetic alterations, where conventional trials would be difficult or impossible to conduct due to limited patient numbers.

The goal in basket trials is to identify which cancers respond to the treatment, under the working assumption that if the therapy is effective for some cancer types, it is likely to be effective for others that share the same biological feature. This supposition motivates borrowing information across cancer types. At the same time, the design should maintain appropriate control of false discoveries and ensure adequate statistical power. Most basket‑trial methods borrow information via hierarchical Bayesian models, which presume a priori that treatment effects across arms are positively correlated.

In this paper, we propose a combination of a multi-arm version of Simon's two-stage design \citep{Simon1989} and the Benjamini–Hochberg (BH) multiple testing procedure \citep{Benjamini_BH}.
We find that the proposed procedure has good power under basket‑trial‑relevant alternatives through cross‑arm information borrowing or pooling while preserving False Discovery Rate (FDR) control. Our procedure is easier to implement computationally and requires fewer modeling assumptions relative to hierarchical Bayesian alternative procedures, while being competitive in terms of the procedures' operating characteristics. Since basket trials are typically based on small samples, the Bayesian prior assumptions may have a strong influence on the trials conclusions. Furthermore, we use the FDR and the True Positive Rate (TPR) as performance criteria;
they are suitable for early-phase medical studies, such as basket trials, which are  exploratory or screening-oriented in nature, 
while late-phase (Phase III) confirmatory trials may require strict Family-Wise Error Rate (FWER) control to satisfy regulatory bodies \citep{wason2021controlling}.

We next describe the well‑known Simon’s two‑stage design and review some of the relevant literature.  

%a  natural generalization to multiple arms. This is followed by a discussion of several decision rules for multiple arms, and a comparison between them. 
  
\subsection{Simon's two-stage design}\label{sec-Simonsays}

In Simon’s two-stage design for single-arm trials \citep{Simon1989}, the objective is to control the Type~I error rate $\alpha$ under the null hypothesis $H_0: p \le p_0$ while ensuring power $\beta$ under the alternative hypothesis $H_a: p \ge p_a$,  where $p_a>p_0$. Here, $p$ represents the probability of observing a study‑defined positive treatment response. Thus, there is an indifference zone between $p_0$ and $p_a$, and we are concerned with the probability of rejecting the null hypothesis of a weak effect only when $p \ge p_a$. The design proceeds by specifying an initial sample size $n_1$, an interim rejection threshold $r_1$, a second-stage sample size $n_2$, and a final rejection threshold $r$. After observing $n_1$ patients, the number of positive responses $X_1$ is compared to the early stopping boundary $r_1$. If $X_1 \le r_1$, the trial is terminated; that is, no further samples are taken; otherwise, enrollment continues to the second stage, and the maximal number of observations is $n:=n_1+n_2$.
In the second stage, an additional $n_2$ observations are collected, yielding a total number of positive responses $X = X_1 + X_2$. The final decision rule compares $X$ to the total response threshold $r$. If $X > r$, the trial rejects the null hypothesis in favor of the alternative, indicating that the true response rate is likely at least $p_a$. A rejection is sometimes called a discovery in the literature, that is, that a treatment is effective. The thresholds $(r_1, r)$ and sample sizes $(n_1, n_2)$ which define the design and the rejection rule are chosen to satisfy
\begin{equation}\label{aabb}
P_{p_0}(X_1 > r_1,\, X > r)\le \alpha,
\quad\text{and}\quad
P_{p_a}(X_1 > r_1,\, X > r) \ge \beta,
\end{equation}
ensuring control of the Type~I error and desired power.

Following Simon, the above procedure does not permit rejection of $H_0$ after the first stage. Simon says: 
``it would be possible to reduce expected sample sizes ... by termination early if the number of responses in the first
stage exceeds the final decision criterion $r$. This would have a negligible effect
on performance under $H_0$". Furthermore, the extra sampling amounts to treating more patients with a treatment deemed effective. In the procedures we shall consider, rejecting a terminated arm is allowed.

Simon proposed to  optimize the design subject to the constraints in \eqref{aabb} according to two criteria. The first, the \textit{optimal} criterion, minimizes the expected sample size under the null, that is, the expected number of patients treated by an ineffective therapy, which is
\[
{E}_{p_0}(N) = n_1 + n_2 P_{p_0}(X_1 > r_1).
\]
The second, the \textit{minimax} criterion, minimizes the maximal sample size $n$. Typically, there are several designs that have the same minimal sample size $n$, and then the design with minimal ${E}_{p_0}(N)$ among them is chosen.  In Simon's words ``In addition to these constraints [$\alpha$ and $\beta$], we wish to minimize the number of patients treated with a drug of
low activity." This is particularly important in basket trials in oncology, where it may take weeks or even months to observe a response to a given therapy.

%\yrc{David: read from here to the end of the section and ...}

In this paper we concentrate on Simon's optimal criterion, rather than the minimax one, for several reasons.
(i) The optimal design minimizes the expected sample size under the null, meaning fewer patients are expected to be exposed to an ineffective treatment on average. This aligns with ethical priorities in early-phase cancer trials (ii) The minimax design entails larger first‑stage sample sizes ($n_1$) because, under this criterion, there is no advantage to choosing a small $n_1$. This diminishes the benefit of using a two‑stage design for early elimination of ineffective treatments.
(iii)   Simon's optimal criterion is widely implemented in published Phase II oncology studies.

The BH procedure based on a multi-arm Simon-type design, which we advocate, competes well and often dominates the natural competitor procedures we consider under the optimal criterion. 

%Under the minimax criterion it remains a viable candidate, although no single procedure clearly dominates the others.

\ignore{ IGNORE
Suppose that $x_1,x$ is observed.
\[
P_{p_0}(X_1 > x_1,\, X > x)
\]
Suppose that $x_1 \le r_1$. Then $x_1=x$ and 
\[
P_{p_0}(X_1 > x_1,\, X > x)=P_{p_0}( X > x).
\]

\[
P_{p_0}( X > x)
\]
END IGNORE}

\subsection{Related work on basket trials and sequential designs with FDR control}

Several survey papers on basket trials have appeared in recent years, detailing specific studies and reviewing the various methodological approaches to sampling and decision‑making. For further background, see, for example, \cite{Pohl2021,tu2025biomarker} and \cite{kasim2023basket}.   Several other Bayes hierarchical models are reviewed in \cite{Daniells} and in \cite{zhou2024bayesian}.

Simon’s procedure applies to a single disease–treatment setting. When a treatment is to be evaluated across several diseases, as in basket trials, the problem becomes one of multiple testing, since each disease represents a separate hypothesis about treatment's efficacy. Then the question arises, whether to adjust for 
multiplicity and which error rate
should be controlled, such as the per comparison error rate
or the family-wise error rate \citep{kaizer2019basket,he2022efficiency}.

\cite{Zhou} proposed a natural Simon‑type sampling procedure for multiple
testing of $K$ simple hypotheses $H_{k0}: p = p_0$ vs $H_{ka}: p = p_a$, $k={1,\ldots,K}$, in which, for each arm $k$, an initial sample of size $n_1$ is collected and the corresponding positive response-count $X_{k1}$ is observed. If $X_{k1}$ falls below a prespecified futility threshold, the $k$-th null hypothesis is not rejected, that is, the treatment is considered ineffective for the $k$-th condition, and no additional subjects are enrolled in that arm. Otherwise, a second‑stage sample of size  $n_2$ is taken, yielding $X_{k2}$.  Then a test of the global null hypothesis that all $H_{k0}$ are true is performed by taking the sum over $X_k =X_{k1}+X_{k2}$ over the $k$ arms not terminated in the first stage and rejecting it if the latter sum exceeds a given threshold. This procedure only tests the global null, and provides no information regarding individual diseases.

%While the two-stage sampling design is similar, we have a different objective: instead of testing the global null hypothesis the aim is to identify the individual baskets in which the treatment is effective while controlling the FDR.

Other extensions of Simon's two-stage design address related
but different objectives. \cite{Jones} and \cite{Parashar}
consider trials with biomarker-positive and biomarker-negative
patient populations assuming an ordering in the response probabilities and aiming to control the family-wise error rate, while \cite{Thall} consider the selection
of the most promising among several treatments. In contrast,
the objective in basket trials is to identify all indications
for which a given treatment is effective.
Using similar generalizations of Simon's procedure to multiple testing, \cite{Jones} and \cite{Parashar} consider testing biomarker-positive and negative populations, with decision rules that do not involve borrowing. 

The most common approach to the analysis of basket trial data is the Bayesian hierarchical framework. In this setting, the positive response probabilities are assumed to be hierarchically generated and positively correlated. Under various assumptions, the posterior distribution of the parameters is approximately multivariate normal with a positive correlation structure. Consequently, the posterior mean treatment effect for a specific group takes (approximately) the form $w\overline X + (1-w)X_k$, where $\overline X$ is the overall average outcome across all baskets, and $w \in [0 ,1]$ is a shrinkage weight determined by the prior parameters. We consider such a procedure in Section \ref{sec:BetaBin}.
        
The paper \cite{Berry} considers using a Simon-type procedure within each of several arms, and a Bayesian hierarchical model for $p_k$, the probability of positive response in arm $k$.  Rather than relying directly on the observed proportion of positive responses in arm k, the decision to continue sampling and the final decision rule are based on the posterior distribution of $p_k$.  For small samples that are typical in basket trials, the choice of the prior for $\{p_k\}$ and the specification of the hyperparameter of the hierarchical model are expected to affect the results.  We describe the procedure of \cite{Berry} in detail in Section \ref{Berries} below, and compare it to other procedures. 
        
\cite{zabor2022bayesian} propose a Bayesian design based on a multisource exchangeability model. This model specifies a prior on pairwise exchangeability between all pairs of baskets and computes posterior probabilities of efficacy by averaging over different configurations of pairwise exchangeability. They calibrate their procedure under the global null hypothesis (where the FDR coincides with the family-wise error rate).  However, this does not guarantee FDR control under arbitrary configurations of treatment effects (as can be seen from the basket-specific false positive rates reported in Table 1 in the supplementary material which imply a FDR $>0.05$ in a scenario with one active and nine inactive baskets, exceeding the nominal level of 0.05.) A further limitation is that their multisource exchangeability approach does not account for the partition structure implied by transitivity of exchangeability.

In the basket trial design proposed by \cite{fujikawa2020bayesian}, futility stopping and
the final test decisions are based on a beta posterior distributions of the response probabilities. Starting from a beta prior, the corresponding beta posterior is adjusted to induce borrowing between arms having similar data.
 The amount of borrowing depends on the similarity between the observed individual response rates in the different baskets. This borrowing mechanism can be viewed as an empirical Bayes approach and
is related to the power prior approach \citep{baumann2025basket}. \cite{baumann2022monotonicity} noted that the proposed borrowing approach may lead to rejection rules that are non-monotonic in the observed number of responses.

\cite{kaizer2022bayesian} compare the frequentist Simon's two-stage 
design with Bayesian sequential designs with multiple interim analysis, with and without information
borrowing across baskets. Information borrowing is realized with a
 Bayesian model and used for  interim as well as final
decisions. 

%In contrast, in our BH-based procedure,
%interim stopping decisions are made independently for each
%basket, and information borrowing is induced by the multiple
%testing procedure at the final analysis.

\cite{zehetmayer2005two} considered a two-stage design controlling the FDR focusing on the setting with a large number of hypotheses where the overall sample size across all hypotheses is fixed. A certain fraction of the sample size is distributed across all considered hypotheses. After the interim analyses, sampling is continued only for hypotheses where the interim test statistics exceeded a certain threshold. The second stage sample size for each hypothesis is then the remaining overall second stage sample size equally distributed among the selected hypotheses. The fraction of total sample size allocated to the first stage and the interim threshold are optimized to maximize the average power under certain assumptions on the alternative. The optimization, however, is based on asymptotic approximations of the power assuming large numbers of hypotheses.

In this paper, we focus on small-sample basket-trial settings and combine two ideas that have largely been studied separately: Simon-type two-stage sampling and the BH procedure that controls FDR in multiple testing. We place particular emphasis on information borrowing across baskets. Whereas \cite{Zhou} extend Simon's design to test only a global null hypothesis, our objective is to identify the specific indications for which a treatment is effective. In contrast to the Bayesian information-borrowing approaches that dominate the basket-trial literature, such as \cite{Berry}, \cite{fujikawa2020bayesian}, and \cite{zabor2022bayesian}, our
procedure, which combines the BH multiple-testing procedure with a multi-arm extension of Simon's two-stage design,  
is fully frequentist. It requires substantially fewer modeling assumptions and avoids posterior computations that are often complex and whose operating characteristics may depend strongly on prior specifications in the small-sample settings typical of Phase II screening basket trials. At the same time, we demonstrate that substantial information borrowing can be achieved through the BH procedure itself. Unlike the asymptotic large-scale framework considered by \cite{zehetmayer2005two}, we derive an exact algorithm for
computing the procedure's power. Our procedure guarantees prespecified levels of FDR and true positive rate, and we compare its power and degree of information borrowing according to several suitable criteria, with those of a fixed-threshold decision rule, an empirical Bayes pooling procedure, and a decision rule based on a Bayesian hierarchical model.

        \section {Multi-arm design, operating characteristics, and decision rules}
        
        \subsection{ A multi-arm Simon design}\label{multisimon}
        In a typical basket trial, a single treatment is evaluated across K different diseases, such as multiple types of cancer that share a common biomarker.
         For each disease, $k \in  {\cal K}:= \{1,\ldots,K\}$, we test the null hypothesis $H_{k0}: p_k \le p_0$ against the alternative hypothesis $H_{ka}: p_k \ge p_a$, with an indifference zone discussed above, where $p_{k}$ denotes the true probability of a positive response. If  $p_{k}  \le p_0$, the treatment is regarded as ineffective or inferior to the current standard therapy. Our goal is to identify cases where $p_k>p_0$  and especially where $p_k \ge p_a$. 
         
        We adopt the multi-arm data‑collection framework of \cite{Zhou}. In stage~1, each treatment enrolls $n_1$ patients, yielding a positive-response counts $X_{k1}$.  
          A treatment proceeds to stage~2 if and only if $X_{k1} > r_1$; otherwise, it is pruned and no further sampling is conducted for that treatment. 
           For each continuing treatment, an additional $n_2$
             patients are enrolled and the positive-response count $X_{k2}$ is recorded. 
       For $k \in \cal K$ set $X_k=:X_{k1}+X_{k2}I(X_{k1} > r_1)$, assumed mutually independent, and $N_k=:n_1 +n_2 I(X_{k1} > r_1)$ is the random sample size.
     The parameters $n_1, r_1$ and $n_2$ of this design and  $n =: n_1 + n_2$  will be discussed below, along with several potential approaches for testing the hypotheses and evaluating the procedures' performance.
  
  \subsection{Operating Characteristics}\label{criteria} 
  \subsubsection{Frequentist criteria}\label{sec:Freq_criteria}
  In the setup of Section \ref{multisimon}, consider testing procedures that determine which null hypotheses to reject based on the observed data.
  Let $R$ denote the number of hypotheses that are rejected by a given procedure, $V$ the number of rejected true null hypotheses, and $S$ the number of rejected false null hypotheses (for which $p_k>p_0$), so that $R=V+S$. 
  Then FDR (False Discovery Rate) is defined by 
\begin{equation}\label{eq:FDR_def}
  \text{FDR}=\max_{ (p_1,\ldots,p_K) \in {\cal P}}  E_{p_1,\ldots,p_K}\left(\frac{V}{R\vee 1}\right)    
  \end{equation}
   %\,\,\,\text{and}\,\,\, TPR = E\left(\frac{S}{K_1}\right),$$
   where the expectation is over the distribution of the data under a given configuration of the parameters $p_k$, and ${\cal P}$ is the set of all configurations. %and $TPR$ is defined for $K_1>0$. 
   Note that if $R=0$ then $V=0$ and $FDR=0$. The power of a procedure is expressed by TPR (True Positive Rate) and will be denoted below by $\text{TPR}_{\text{Freq}}$ to distinguish it from a Bayesian version defined later, $\text{TPR}_{\text{Bayes}}$. Given $(p_1,\ldots,p_K)$, let ${\cal K}_1=\{k: p_k \ge p_a\}$, $K_1 = |{\cal K}_1|$, that is, the (unknown) number of false null hypotheses, and let ${\cal K}_0={\cal K} \setminus {\cal K}_1$. Set
\begin{equation}\label{eq:TPR_def}
\text{TPR}_{\text{Freq}} =\min_{ (p_1,\ldots,p_K) \in {\cal P}_1}  E_{p_1,\ldots,p_K}\left(\frac{S}{K_1}\right),    
\end{equation}
where, 
\begin{equation} \label{eq:P_1}
{\cal P}_1:=\{ (p_1,\ldots,p_K) \in (0,1)^K : K_1 >0, \text{ and $p_k=p_0$ for $k \in {\cal K}_0$} \}.    
\end{equation}
   Notice that in ${\cal P}_1$, $p_k=p_0$ under the null, while in ${\cal P}$, $p_k\le p_0$ under the null. The reason for this difference is that the minimum power may be attained at $p_k=0$, a configuration that is generally regarded as unrealistic and is therefore excluded. A similar assumption appears, for example, in \cite{Zhou}, and it is Assumption 1 in \cite{preusse2025Dickhaus}. Another difference, is that in ${\cal P}_1$, $K_1 >0$, while in ${\cal P}$ we allow $K_1=0$. This is because power is defined only when at least one alternative is correct. 
   %the minimum is over all values of $K_1>0$ and $p_k$'s of which $K_1$ satisfy $p_k \ge p_a$ (\textcolor{red}{shall we say $p_k=p_a$ and then the minimum is only over $K_1$? not that next we set $p_k=p_0$... }) and the rest satisfy $p_k = p_0$, so that under such configurations, $K_1$ is the number of false nulls. 
   Note that in the definition of TPR, the focus is on rejections corresponding to sufficiently large  $p_k$'s, and it is often taken as a measure of power at a chosen point in the parameter space. Note that ${\cal P}_1$ assumes no $p_k$'s in the indifference zone.
   
   In the above data collection design, the maximal number of observations in each arm is $n$, while $Kn$ specifies the trial’s maximal sample size. We also consider
   $E_{p_0}(N)=n_1+(n-n_1)P_{p_0}(X_{k1 > r_1}),$ where $N$ is the number of patients per basket in the study and the expectation is under the null hypothesis; thus, under the global null hypothesis, $KE_{p_0}(N)$ represents the expected number of patients treated with an ineffective therapy in the entire basket trial. 
   
   In the spirit of \cite{Simon1989}, given a decision rule (see Section \ref{sec:decision_rules} below), the optimization problem we consider is
   \begin{equation}\label{eq:prob_def}
    \min_{(n_1,r_1,n_2)} E_{p_0}(N) \text{ subject to } {\rm FDR} \le \alpha \text{ and } {\rm TPR}_{\rm Freq} \ge \beta.   
   \end{equation}
   That is, given $p_0,p_a,K,\alpha,\beta$ and a decision rule, the optimal design is defined by the parameters $n_1,r_1,n_2$  that minimize the expected sample size $N$ under the global null, subject to constraints on FDR and TPR. 

    Besides ensuring that the procedures under consideration satisfy the standard frequentist multiple-testing criteria of FDR and a minimum-TPR requirement, we also evaluate their performance with respect to two criteria that quantify the extent of information borrowing across arms. These criteria are introduced in the following two subsections.
     %In the tables below, and it is defined as the probability of rejection of each single hypothesis in the second group, which is the same as the expected number of rejections in this group divided by its size. 

\subsubsection{A three-group criterion}

We consider a setting in which the $K$ baskets are divided into three groups $B_0$, $B_1$ and $B_2$ of sizes $\lfloor K/3 \rfloor$, $\lfloor K/3 \rfloor$, and $K-2\lfloor K/3 \rfloor$, respectively. 
The values of $p_k$ in the first, second and third groups are $p_k=p_0$, $p_k=p_a$ and $p_k=0.7$, respectively.
%In the first group, $p_k=p_0$. In the second group, $p_k=p_a$ and we consider $p_0=0.15$, $p_a=0.35$ and \yrc{?????}. 
Recall that $p_a$ may represent a clinically significant effect size that is worth detecting but is not particularly large. In the third group, the success probability is substantially higher, with $p_k=0.7$. This choice is, of course, somewhat arbitrary and serves as a benchmark representing a high response rate that is expected to influence other arms when information borrowing takes place. In many oncology studies, a response rate of approximately 45\% is a common target. A response rate of 70\% is rather high, but not implausible; see, for example, \cite{drilon2018efficacy}.

 The quantity of interest in this scenario is
 $$
 \text{Power}_{\text{mix}}
 = P(\text{reject } H_{0k} \text{ where } k \in B_1)= E(S_1)/{\lfloor K/3 \rfloor},
 $$
 where $S_1$ denotes the number of rejected hypotheses from $B_1$. This measure quantifies the extent to which the highly effective baskets in the third group influence inference for the moderately effective baskets in the second group. A higher value of $\text{Power}_{\text{mix}}$ indicates stronger information borrowing induced by the third group.

  \subsubsection{A Bayesian criterion}
  
  Basket trials are typically conducted under the belief that the hypotheses across different arms are correlated. A Bayesian statistician may encode this belief through a prior distribution on the underlying parameters, which in turn induces a prior distribution on $K_1$. Under such a prior, the distribution of $K_1$ places greater mass on both low and high values, reflecting the belief that many arms are either jointly effective or jointly ineffective. 
  
 For this purpose, we propose a model for the correlation between the arms that is in the spirit of common Bayesian models for basket trials. Let $J_k$ denote the random indicator that $H_{k0}$ is false, that is 
 $p_k \ge p_a$. We assume that $J_k \sim {\rm Bernoulli}(1/2)$ for each arm $k$ and $Cor(J_k,J_{k'})=\rho$ for $k\ne k'$,  where $\rho$ is a parameter that needs to be determined. We do this by considering a latent random variable $\theta \sim {\rm Beta}(a,b)$, and assuming that
 given $\theta$, $J_1,\ldots,J_K \sim^{iid} {\rm Bernoulli}(\theta)$. The assumption $J_k \sim {\rm Bernoulli}(1/2)$ on the marginal distribution of $J_k$, readily implies
   \[
   1/2=\frac{a}{a+b}~,~\rho=\frac{1}{a+b+1}.
   \] 
    
  Under this model we have that the number of true $H_{ka}$'s  $K_1=\sum_{k=1}^K J_k$ has the Beta-binomial distribution, and we can readily compute $P(K_1=j\mid K_1>0)$. We define
  \begin{equation}\label{eq:TRP_K1_def}
  \text{TPR}(K_1):= E\left( \frac{S}{K_1}\right),    
  \end{equation}
 where the expectation is under the configuration that $K_1$ $p_k$'s equal $p_a$, and the rest equal $p_0$.
  %For most decision rules, $ES$ depends on $K_1$ and so does $ES/K_1$, which we denote be TPR$(K_1)$. 
  We then define    
  \[
   \text{TPR}_{\text{Bayes}}:=\sum_{j=1}^K \text{TPR}(K_1) P\left(K_1=j \mid K_1>0 \right).
   \]
   We chose to calculate $\text{TPR}_{\text{Bayes}}$ under $\rho=0.8$ which leads to either large or small $\theta$ with high probability;  specifically, $P(\theta<0.1)+P(\theta>0.9) \approx 0.76$.
    We shall use {TPR}$_{\text{Bayes}}$ as one of the measures for comparison between procedures, to take the Bayesian point of view into account.

 \subsection{Decision rules} \label{sec:decision_rules}

  We briefly outline the decision rules to be considered, with full details provided in Section \ref{rules}.
  \begin{enumerate}
  	 \item \textbf{BH}: {With $X_k$ defined in Section \ref{multisimon}, set $G(x)=P_{p_0}(X_k \ge x)$.  If  $X_k$ is observed, and its distribution function  under $p_k=p_0$ is denoted by $F_{0}$, then the p-value associated with $X_k$ is denoted by $P_k$ and defined by
     \begin{equation}\label{eq:pvalue1}
     P_k=G(X_k)=1-F_{0}(X_k-1),
     \end{equation}
     where the second equality holds because $X_k$ is integer-valued.}
     The distribution of the p-values depends on the true values of the $p_k$ that govern $X_k$. We assume the p-values are independent, that is, the different arms are independent, and apply the BH procedure.
     \item \textbf{Fixed threshold, dubbed ``Fixed"}: 
   For the sampling procedure of Section \ref{multisimon}, the $k$th hypothesis is rejected if $X_k:= X_{k1}I\{X_{k1} \le r_1\}+(X_{k1}+X_{k2})I\{X_{k1} > r_1\} > r$, for some constant $r$. 
  \item \textbf{An empirical Bayes pooling procedure, dubbed ``Pool"}: This is our version of a hierarchical Bayes procedure, based on a prior distribution on the $p_k$'s that reflects the expectation that they are positively correlated. The posterior parameters are based on an empirical Bayes estimation of the prior's parameters.  The decision is then based on the posterior parameters. 
  %\yrc{in 3 before we had two procedures: your empirical Bayes, and Berry. Now I split then 4 procedures. }

  \item \textbf{A hierarchical Bayes procedure akin to \cite{Berry}}, \textbf{dubbed ``Berry"}:  This is Berry-type decision rule embedded in our proposed sampling design. It is a hierarchical Bayes procedure in which the prior is a fully specified diffuse prior on the logit-scale variance that induces a strongly U-shaped prior behavior for $p_k$.
  It allows the data to specify the amount of information borrowing.
\end{enumerate}

  In all these decision rules, it is possible to reject an arm even if it is terminated in the first stage, although it is very unlikely.

 \subsection{The FDR criterion and borrowing }
Regardless of the specific procedure used to enforce an FDR bound, the criterion itself inherently encourages borrowing or sharing of information. When the number of rejections $R$ (see Section \ref{sec:Freq_criteria}) is large, an incorrect rejection entails a relatively small increase in the FDR, which in turn permits more aggressive rejection behavior. Allowing more rejections when $R$ is large is effectively equivalent to borrowing information across hypotheses. On the other hand, when $R$ is small, the cost of a wrong rejection to FDR is high, so a small $R$ discourages borderline rejections, again reflecting a form of borrowing, namely following the majority. We later show that the BH procedure induces borrowing, and compare it with other procedures that incorporate borrowing more explicitly.

\section{Decision rules for Basket Evaluation}\label{rules}
We present four decision rules based on the data collection design described in Section \ref{multisimon}. The first two procedures below are not Bayesian, to be followed by two Bayesian procedures.
The BH decision rule is presented first, and our main goal in presenting the other procedures is to compare them to BH.

Our overall recommendation is to adopt the BH decision rule for basket trials. As we shall see,
1) It provides effective information borrowing while maintaining control of both FDR and TPR.
2) It achieves these operating characteristics with sample sizes that are not significantly larger - and typically smaller - than those required by the other natural competing procedures evaluated here.
3) It is straightforward to implement, as the optimal design and decision rule are obtained explicitly rather than through simulation‑based optimization.  
An R implementation for computing the optimal BH design is available at \url{https://github.com/davazriel/basketBH}.

\subsection{BH} \label{sec:BBHH}

As in \eqref{eq:pvalue1}, consider the p-values $P_k := 1-F_{0}(X_k-1)$ where $F_{0}$ denotes the distribution of $X_k$ under $p_0$, and let $P_{(1)} \le P_{(2)} \le \ldots \le P_{(K)}$ denote their order statistics. Let $R$ denote the largest $k$ such that $P_{(k)} \le \frac{k}{K}\alpha$, and reject the hypotheses $H_{k0}$ for $k$ that belongs to the smallest $R$ p-values. If there is no $k$ that satisfies $P_{(k)} \le \frac{k}{K}\alpha$, there are no rejections. This well-known procedure guarantees $FDR \le \alpha$ for any valid and independent p-values, and for any configuration of the $p_k$'s.  The computation of the TPR for the BH procedure is described in Section \ref{sec:TPRBH}.

The BH decision procedure is conducive to decision-level borrowing. If $\ell-1$ of the p-values are small (and their associated hypotheses are rejected) then the next hypothesis is compared to $\frac{\ell}{K}\alpha$, which is relatively large if $\ell$ is large. This amounts to borrowing when the number of rejections is high. A similar argument shows that in the presence of very few rejections and many large p-values,  borderline p-values  will be compared to $\frac{\ell}{K}\alpha$ with a small $\ell$, and will   tend not to be rejected. 

This property of the BH procedure was noted earlier in a different context in \cite{finner}, where it is pointed out that researchers can cheat and reject more hypotheses of interest to them by adding hypotheses of no interest that are known to have p‑values near zero. In typical early‑phase basket trials, such as those in oncology, adding such null hypotheses is not realistic, and in our context the borrowing property is advantageous.

\subsection{Fixed}\label{sec:Fixed} 
In this procedure, each hypothesis is rejected if $X_k:= X_{k1}I\{X_{k1} \le r_1\}+(X_{k1}+X_{k2})I\{X_{k1} > r_1\} > r$ independently, for a prescribed threshold $r$.
The procedure is defined by the parameters $n_1, r_1, n$ and $r$. 
%which are selected to minimize 
%either $n$ (minimax criterion) or 
%$E_{p_0}(N)$ (optimality criterion), subject to the constraints $FDR \le \alpha$ and $TPR \ge \beta$. 
This represents the most straightforward extension of Simon’s procedure; clearly, it does not incorporate any borrowing across baskets.

\subsection{Pool }\label{sec:BetaBin}
%Basket trials are typically used when a treatment is believed to have a similar effect across distinct diseases that share a common etiology\textemdash for example, cancers arising in different tissues but driven by the same molecular mutation. Such a belief naturally motivates a  Bayesian formulation in which the positive response probabilities $p_k$ are modeled as correlated random variables generated from a parametric mechanism. When the parameters of this mechanism are estimated from the data, the resulting approach corresponds to an empirical Bayes procedure.
 
 We propose a model that is conceptually related to, though simpler than, the framework of \cite{Berry}, and several of the models surveyed in 
 \cite{Pohl2021} (models (xiv)--(xvii) in their notation).
 Its simplicity enables an explicit decision rule. As with several Bayesian and hierarchical Bayesian decision rules, the procedure considered here determines the decision regarding $H_{k0}$ using a statistic formed as a linear combination of the outcome in arm $k$ and the outcomes observed across all other arms.

 In the standard beta-binomial model where $X\mid p \sim \text{Binomial}(n,p)$ and $p \sim \text{Beta}(a,b)$, the posterior distribution of $p$ given $X=x$  is $\text{Beta}(a+x, b+n-x)$, whose mean is $\frac{a+x}{n+a+b}$. A straightforward calculation shows that the same is true when the binomial distribution is replaced by the distribution of $X$ under the Simon two-stage design. %Let me denote this distribution by $\text{Simon} (p,r_1,n_1,n_2)$.
 
 Fix $r_1,n_1,n_2$; as in Section \ref{multisimon} set $X_k:=X_{k1}+X_{k2}I(X_{k1} > r_1)$, assumed mutually independent, where $X_{kj}\sim \text{Binomial}(n_j,p_k),\, j=1,2 $, and $N_k=:n_1 +n_2 I(X_{k1} > r_1)$. 
 Assume the Bayesian model with a common prior $p_1,\ldots,p_K \sim^{iid} \text{Beta}(a,b)$. Then $p_k \mid \{X_k =x, N_k = m_k\} \sim \text{Beta}(a+x, b+ m_k -x)$, $k=1,\ldots,K$, and  the Bayes estimator of $p_k$ is $\hat{p}_k^{(B)} := \frac{a+ X_k }{a+b+N_k}$.

 Consider now an empirical Bayes approach. We choose $a,b$ such that the prior mean is equal to the empirical mean, i.e., $\frac{a}{a+b} = \overline{p}$, where $\overline{p} = \frac{1}{K} \sum_{k=1}^K X_k/N_k$. This preliminary estimator is based on the observation that $P(X_k=x,N_k = m_k )=C_x p_k^x(1-p_k)^{m_k-x}$ where $C_x$ depends on the design constants and on $x$, but not on $p$, and therefore the MLE of $p_k$ is $X_k/N_k$.
An additional parameter $v$ determines the variance of the prior, i.e. $\frac{a b }{(a+b)^2 (a+b+1)}=v$.   This yields
 \[
 a=\lambda \bar{p} , ~ b = \lambda(1-\bar{p}) ,~\text{ where }\lambda:= \frac{\bar{p}(1-\bar{p})}{v}-1.
 \] 
 The resulting empirical Bayes estimator is
 \begin{equation}\label{eq:hat_p_k}
  \hat{p}_k := \frac{\lambda \bar{p}+X_k}{\lambda + N_k},   
 \end{equation}
 which is a linear combination of the total number of positive responses and the number of positive responses in arm $k$, thereby inducing borrowing across arms. Such combinations commonly arise in Bayesian and hierarchical Bayesian frameworks.
 
 %\textbf{We can estimate $v$ from the data, which amounts to moment estimation.}
 
 %\textcolor{red}{We can compute $$P(X_k=x) \approx C\int_0^1 p^x(1-p)^{n_k-x}\frac{{p^{a-1}(1-p)
 %^{b-1}}}{B(a,b)}dp=\frac{B(a+x, b+n_k -x)}{B(a,b)},$$ where $B(a,b)=\Gamma(a)\Gamma(b)/\Gamma(a+b)$. The constant $C$ depends on whether $x \le r_1$ or $x > r_1$ (but not on $a,b$). However, it is easy to see (and hopefully correct) that also for $x > r_1$ it is just a constant. \\
 %Thus an MLE of $a$ and $b$ can be obtained by computing $$max_{a,b} \prod_{k=1}^K \frac{B(a+X_k, \, b+n_k -X_k)}{B(a,b)}. $$
%I asked Copilot, and it gave me a program that claims to computes this max, and it runs  in no time. I believe that with $K=6$ the estimates are rough, but not meaningless. Also I believe that a better estimate instead of $\overline{p}$ above is 
%$\overline{p} = \frac{\sum_{k=1}^K X_k}{\sum_{k=1}^K n_k}$. This may suggest a value of the weight $\lambda$ and we can check if it works. If so, then it seems like a natural, understandable, and reasonable Bayesian approach.}

 We consider the procedure that rejects the null hypothesis $H_{k0}: p_k \le p_0$ if $\hat{p}_k > c$ for a predetermined $c$. The amount of borrowing reflected in $\hat{p}_k$ is governed by $\lambda$, with larger values of $\lambda$ indicating stronger borrowing. A large $\lambda$ corresponds to a small variance $v$, implying greater similarity among the $p_k$’s and therefore justifying increased borrowing.

 We consider two versions of this procedure. In the first version, $\lambda$ is fixed, and 
 the purpose is to find $r_1,n_1,n_2$ and $c$, that 
 solve problem \eqref{eq:prob_def}, that is, to minimize 
 the expected sample size $E_{p_0}(N)$
 %either by the ``optimal'' or ``minimax'' criteria, 
  under FDR and TPR constraints. In the second version, we choose $r_1,n_1,n_2$ as the optimal values under the fixed decision rule (Section \ref{sec:Fixed}), which corresponds to $\lambda=0$. Then we want to find the value of $\lambda$ for which this choice of $r_1,n_1,n_2$ is still valid and maximizes $\text{TPR}_{\text{Bayes}}$. Specifically, for each value of $\lambda$ (in a certain grid) we find the minimal value $c_\lambda$ such that $FDR \le \alpha$. Then $\text{TPR}_{\text{Freq}}$ and $\text{TPR}_{\text{Bayes}}$ are calculated. We choose $\lambda^*$ with the maximal value of $\text{TPR}_{\text{Bayes}}$ such that $\text{TPR}_{\text{Freq}} \ge \beta$; see below Section \ref{sec:comp.beta} for more details. 
{$\text{TPR}_{\text{Bayes}}$  is one of our criteria for comparing the different decision rules under consideration, and it is expected to attain a high value when the hypotheses are positively correlated under the true data-generating model. }

%\yrc{\textbf{A suggestion to have  monotonicity in $p_k$}: first note the monotonicity in each $p_k$ makes much sense. If you have a better treatment, it should show!} 

%\yrc{Set $\overline{p} = \frac{1}{K} \sum_{k} X_k/N_k$, where the sum is only over arms $k$ the pass the first stage. Assume that arms stopped at the first stage are not rejected. The quantity  $\hat{p}_k := \frac{\lambda \bar{p}+X_k}{\lambda + N_k}$ is increasing in $\lambda$. It is also stochastically increasing in each $p_\ell$ for arms $\ell$ that pass to the second stage. Set $\lambda$ to be an increasing function of $M$ = the number of arms that pass to the second stage. This means that the weight given to $\bar{p}$ increases if more arms pass, which makes sense because we trust arms that pass more as they are based on more observations. Also, arms tend to pass if their $p_k$ is large. So we can set $\hat{p}_k := \frac{\lambda \bar{p}+X_k}{\lambda + N_k}$, where, for example, $\lambda=\delta\frac{M}{K}$ and $\delta$ is a parameter to be determined as $\lambda$ was before.}

\subsection{Berry}\label{Berries}

%\dac{I made some edits below}

%We now describe a hierarchical Bayes procedure proposed by \cite{Berry}. The data collection is composed of stages and interim analyses. Given a Bayesian model (see below), the updated current posterior
%distribution of the $p_k$, denoted by $G_k$, is used to decide whether to stop accrual or to continue at arm $k$ after each interim analysis. If $G_k(p_{mid}) \ge 0.95$, where $p_{mid}=(p_0+p_a)/2$, the $k$th arm is terminated and $H_{k0}$ is not rejected. Otherwise sampling continues to the
%maximum sample size. In a version of the procedure, $H_{k0}$ is rejected if in an interim analysis $G_k(p_{mid}) \le 0.1$. For the arms $k$ in the final stage, %$H_{k0}$ is rejected  if the current $G_k$ satisfies $G_k(p_0) \le t_k$. Here the sample size of each stage is decided in advance, and the only parameters in this formulation are the $t_k$'s.
%They are chosen to satisfy a type I error of 0.1 in each arm. 
%To compare with the procedure we consider, the $t_k$'s are chosen to satisfy the FDR constraint as mentioned below in Section \ref{sec:Berry.comapre}. 

The hierarchical Bayes model of \cite{Berry} is as follows. Set $\theta_k=logit(p_k)-logit(p_a)$ and $\theta_k \sim N(\mu, \sigma^2)$, $k=1, \ldots K$. 
%In \cite{Berry} only the case $K=4$ is considered.  
Then set $\mu \sim N(\mu_0,10^2)$, where $ \mu_0=logit(p_0)- logit(p_a)$ (= -1.34 in  \cite{Berry}), 
and $\sigma^2 \sim Inverse-gamma(0.0005, 0.000005)$.  Under this assumption, $\sigma^2$ has an infinite expectation under the prior, and it is very large with high probability. For example, $P(\sigma^2>10000)\approx 0.99$. This implies that a priori the parameters $\theta_k$ are almost iid with a noninformative (almost uniform) prior with high probability; however, this induces an informative prior on $p_k$, which is highly concentrated near zero and one.
Let $G_k$ denote the posterior of $p_k$ at the end of the trial. 
Berry's decision rule is to reject $H_{k0}$  if  $G_k(p_0) \le t$. 
To compare with the procedures we consider, the value of $t$ is chosen to satisfy the FDR constraint as mentioned below in Section \ref{sec:Berry.comapre}. 

Berry's sampling design begins with an initial sample of 10 observations per arm, followed by sequential accrual in batches of 5 observations, with the possibility of early stopping within individual arms. 
To facilitate comparison with the BH-based design, we consider only a two-stage design, using the sample sizes that are optimal for the BH procedure.

 \section{Comparison of procedures and computational methods} \label{sec:comp}
In this section we discuss computational aspects of the procedures described above. For the decision rules BH, Fixed and Pool, see Sections \ref{sec:BBHH} - \ref{sec:BetaBin}; we want to solve Problem \eqref{eq:prob_def}, which involves constraints on FDR and TRP$_\text{Freq}$.
For the resulting optimal designs, we also calculate  
$\text{TPR}_{\text{Bayes}}$ and $\text{Power}_{\text{mix}}$. 

For all decision rules, we specify below how we verify that the constraints $\text{FDR}\le \alpha$ and $\text{TPR}_{\text{Freq}} \ge \beta$ are satisfied and how we calculate $\text{TPR}_{\text{Bayes}}$ and $\text{Power}_{\text{mix}}$.

\subsection{Computations for BH}\label{sec:TPRBH}
The BH procedure is designed to control the FDR, and thus the constraint $\text{FDR}\le \alpha$ is always satisfied. The following proposition shows that the minimum defining TPR$_{\text{Freq}}$ in \eqref{eq:TPR_def} is attained when $K_1=1$ and $p_k=p_a$ under the single alternative. Recall the notation of ${\cal P}_1$ of \eqref{eq:P_1}; define
\begin{equation} \label{eq:bdP_1}
\partial{\cal P}_1:=\{ (p_1,\ldots,p_K) \in (0,1)^K : K_1 >0, \text{ $p_k=p_a$ for $k \in {\cal K}_1$ and $p_k=p_0$ for $k \in {\cal K}_0$} \}.    
\end{equation}

\begin{proposition}\label{prop:1}
Under the BH procedure, $E_{p_1,\ldots,p_K}\left(\frac{S}{K_1}\right)$ is nondecreasing in each coordinate of $(p_1,\ldots,p_K) \in \partial {\cal P}_1$ and is also nondecreasing in each coordinate of $(p_1,\ldots,p_K) \in {\cal P}_1$ when $K_1$ is kept fixed. Therefore, $\min_{(p_1,\ldots,p_K)\in {\cal P}_1}E_{p_1,\ldots,p_K}\left(\frac{S}{K_1}\right)$  is achieved when $K_1=1$ and $p_k=p_a$ under the single alternative.
\end{proposition}
\begin{proof}
On $\partial{\cal P}_1$ $E_{p_1,\ldots,p_K}\left(\frac{S}{K_1}\right)=E_{p_1,\ldots,p_K}(A)$
where $A$ is the indicator that a particular alternative hypothesis is rejected. It is easy to see that $X_k$ is stochastically increasing in $p_k$ and therefore the associated p-value $P_k$ (see \eqref{eq:pvalue1}) is stochastically decreasing. 
If $p_k=p_0$ and we change it to $p_k=p_a$ then $E_{p_1,\ldots,p_K}(A)$ increases, because in the BH procedure, reducing any p-values can only increase the set of rejected hypotheses. 
%Clearly, changing $p_k$ from $p_0$ to $p_a$ increases $K_1$. 
This shows the result on  $\partial{\cal P}_1$. Increasing $p_k$ from $p_a$ to a larger value, increases $E_{p_1,\ldots,p_K}\left(\frac{S}{K_1}\right)$ by the above property of BH while keeping $K_1$ fixed. The last claim follows readily.
\end{proof}

Thus, in order to solve Problem \eqref{eq:prob_def} for BH we consider all possible triplets $(r_1,n_1,n_2)$ and for each triplet we check whether TPR$(1) \ge \beta$ (defined in \eqref{eq:TRP_K1_def}) {where a single parameter satisfies $p_k=p_a$ and all remaining $p_k$ equal $p_0$}. If it holds, we consider  $(r_1,n_1,n_2)$ a valid design. We then choose the optimal design that minimizes $E_{p_0}(N)$ among all valid designs.

In order to carry out the above computation and also to compute $\text{TPR}_{\text{Bayes}}$ we need to compute  $E_{p_1,\ldots,p_k}\left(\frac{S}{K_1}\right)$ {for all $K_1$}. We do this by an algorithm that was proposed by Gemini, and is given in Section \ref{sec:ES_BH}. To compute $\text{Power}_{\text{mix}}$ we consider an extension of this algorithm described in Section \ref{sec:mixBH}.

\subsection{Computations for Fixed }

%{\bf Fixed Threshold:}\\
%{\bf Proposition:}
%The fixed threshold design under the constraints $FDR_{\text{Freq}}\le \alpha$ and $TPR_{\text{Freq}}\ge \beta$ is equivalent to a single arm design with $\alpha^*=1-(1-\alpha)^{1/K}$ and same power constraint $\beta$.
The following proposition, whose proof is given in Section \ref{sec:proof.prop.2}, allows us to compute the optimal solution to \eqref{eq:prob_def} for Fixed.
\begin{proposition}\label{prop:2}
A fixed‑threshold design satisfies ${\text{FDR}} \le \alpha$ and $\text{TPR}_{\text{Freq}}\ge \beta$ if and only if each arm is tested at significance level $\alpha^*=1-(1-\alpha)^{1/K}$ and power of at least $\beta$.
\end{proposition}

Proposition \ref{prop:2} implies that the solution to \eqref{eq:prob_def} for Fixed reduces to the original formulation of Simon with one arm when $\alpha^*=1-(1-\alpha)^{1/K}$ (\v{S}id\'{a}k correction) and the same $\beta$. 
Notice that the proof of Proposition \ref{prop:2} implies that FDR is controlled under this procedure for all possible combinations of $(p_1,\ldots,p_K)$ when considering $H_{k0}: p_k \le p_0$ versus $H_{ka}: p_k > p_0$ for $k=1,\ldots,K$.  

By Taylor's expansion,
\[
1-(1-\alpha)^{1/K}=\frac{\alpha}{K} + O(\alpha^2),
\]
and thus, this is close to a Bonferroni correction.

Equation \eqref{eq:const} in the proof of Proposition \ref{prop:2} (see Section \ref{sec:proof.prop.2}) shows that TPR$(K_1)$ does not depend on $K_1$ and therefore $\text{Power}_{\text{mix}}=\text{TPR}_{\text{Bayes}}=\text{TPR}_{\text{Freq}}$.
%\textcolor{red}{below in red, do we need it?\\
%Notice that for fixed threshold, $TPR_{\text{Bayes}}=TPR_{Frequentist}$. To compute $FDR_{\text{Bayes}}$ I calculate $FDR(K_1)=E_{K_1} \left[\frac{V}{V+T}I(V+T>0) \right]$ using the distributions 
%$V \sim \text{Binomial}(K-K_1, P_{\text{rej}}(p_0))$ and } 
Let $P_{{rej}}(p)$ denote the probability of rejection of a single arm under $p$.
To compute the TPR, which equals $P_{{rej}}(p_a)$ by \eqref{eq:const}, we use the fact that in all the designs we consider below we have $r_1<r$, implying that there are no rejections in the first stage. We then have
%compute $S \sim \text{Binomial}(K_1, P_{\text{rej}}(p_a))$, where
$$P_{{rej}}(p) := P(X_1>r_1, X> r)= \sum_{x_1 = r_1+1}^{n_1} P_B(x_1;n_1,p) \left[ 1 - F_B(r-x_1; n_2, p) \right],$$
and $P_B(x;n,p)$ and $F_B(x;n,p)$ denote the probability  mass function and CDF, respectively, of a binomial random variable at a point $x$, with the parameters $n$ and $p$.

\subsection{Computations for Pool }
\label{sec:comp.beta}

The computation of TPR$_{\text{Freq}}$ for this procedure is complex, and we compute the minimum only over  $\partial{\cal P}_1$ (see \eqref{eq:bdP_1}) rather than over ${\cal P}_1$, see \eqref{eq:TPR_def}. Clearly, the constraint TPR$_{\text{Freq}}^\partial:=\min_{ (p_1,\ldots,p_K) \in \partial{\cal P}_1}  E_{p_1,\ldots,p_K}\left(\frac{S}{K_1}\right) \ge \beta$ is anti-conservative, allowing smaller sample sizes than the constraint TPR$_{\text{Freq}} \ge \beta$. {It follows that the Pool procedure is somewhat favored when compared to BH; nevertheless, BH still compares favorably.}

For any arm $k$ with $p_k=p_a$, TPR$_{\text{Freq}}^\partial=P(\hat{p}_k >c)$ where $\hat{p}_k$ is given in \eqref{eq:hat_p_k}.
Thus, in order to verify that TPR$_{\text{Freq}}^\partial \ge \beta$ we need to compute $P(\hat{p}_k >c)$.
We do so using the discrete Fast Fourier Transform (FFT) and an algorithm suggested by Gemini. The algorithm is described in Section \ref{sec:comp.p_k}.

We turn to computation of FDR, which involves a maximum over the set ${\cal P}$ of all possible configurations; see \eqref{eq:FDR_def}. 
This becomes computationally infeasible for Pool as there are too many configurations to check. Instead, we compute the maximum over a set $\widetilde{\cal P} \subset {\cal P}$, which again leads to an anti-conservative constraint. Define
  \[
   \widetilde{\cal P}:=\{ (p_1,\ldots,p_k) : K_1 \ge 0, \text{ $p_k = p \in {\cal P}_a$ for $K_1$ indices $k$, and $p_k=p_0$ for the remaining $K-K_1$} \},
 \] 
where
\[
{\cal P}_a:=\left\{p_a, p_a+\frac{1-p_a}{4}, p_a+2 \frac{1-p_a}{4}, p_a+3\frac{1-p_a}{4},1\right\}.
\]
 We check whether
 \begin{equation}\label{eq:cond_FDR}
  \max_{ (p_1,\ldots,p_k) \in \widetilde{\cal P}}  E_{p_1,\ldots,p_k}\left(\frac{V}{R\vee 1}\right) \le \alpha.    
 \end{equation}
This is done by evaluating the expectation using Monte Carlo simulations. 

As mentioned in Section \ref{sec:BetaBin} 
 we consider two versions of this procedure. In the first, $\lambda$ is fixed and we optimize the design, i.e., $r_1,n_1,n_2$ and the threshold $c$, and in the second we fix the design and optimize over $\lambda$. 
 
 In the first version for each possible triplet $(r_1,n_1,n_2)$ we compute numerically the maximal $c$ with {TPR$_{\text{Freq}}^\partial \ge \beta$}, which is computed using the FFT algorithm in Section \ref{sec:comp.p_k}. 
 If Condition \eqref{eq:cond_FDR} is satisfied for this $c$, we record the triplet $(r_1,n_1,n_2)$  as a valid design. 
We then choose the optimal design among the valid ones. 

In the second version, we start with a triplet $(r_1,n_1,n_2)$ that is optimal for the fixed-threshold procedure, which correspond to $\lambda=0$, and
consider a grid of $\lambda$'s.  For each value of $\lambda$ in the grid, we find the minimal value $c_\lambda$ such that Condition \eqref{eq:cond_FDR} is satisfied. Then $\text{TPR}^\partial_{\text{Freq}}$ and $\text{TPR}_{\text{Bayes}}$ are calculated using FFT as mentioned above. We choose $\lambda^*$ with the maximal value of $\text{TPR}_{\text{Bayes}}$ such that $\text{TPR}^\partial_{\text{Freq}} \ge \beta$. 

In both versions we compute $\text{Power}_{\text{mix}}$ using a straightforward extension of the above FFT algorithm.

%\yrc{Should we say somewhere that ``for BH, by the proposition, and also Fixed TPR$_{\text{Freq}}^\partial$ =TPR$_{\text{Freq}}$  whereas for Pooled TPR$_{\text{Freq}}^\partial \ge$ TPR$_{\text{Freq}}$ and this is why in the tables TPR$_{\text{Freq}}^\partial$ appears." }

\subsection{Computations for Berry} \label{sec:Berry.comapre}

%The procedure of \cite{Berry}  
The decision rule of Berry
is computationally complex as it involves Bayesian computations of the posterior and the decision statistics are not explicit. Therefore, we do not optimize the design as in the rest of the procedures but rather fix the design and compare the resulting power to that of BH. For this purpose, rather than using Berry's sampling design, we consider a design with two stages, defined by the parameters $(r_1,n_1,n_2)$ and where the decision rule is determined by the hierarchical Bayes of Berry.

Specifically, we consider the triplet $(r_1,n_1,n_2)$ that determines the optimal BH design and apply it to Berry.
The decision rule is to reject $H_{k0}$ if $G_k(p_0) \le t$ (see Section \ref{Berries}) and we choose {the largest} $t$ such that Condition \eqref{eq:cond_FDR} is satisfied using Monte Carlo simulations {of the frequentist expectation in \eqref{eq:cond_FDR}} and MCMC { to evaluate if $G_k(p_0) \le t$}. The latter is done using the R package ``rjags''. This is similar to the approach in \cite{Berry}, in which the sample sizes in each step are chosen in advance, and the decision is based on the posterior distribution $G_k$ in the way described here.  We then compute $\text{TPR}_{\text{Freq}}$, $\text{TPR}_{\text{Bayes}}$ and  $\text{Power}_{\text{mix}}$ using {similar computations.}.

\section{Results}

\subsection{Comparing the BH, Fixed, and Pool}

In this section we compare the BH, Fixed, and Pool procedures. In Section \ref{sec:BH_vs_HB} below we consider the BH versus Berry.  

{The BH procedure guarantees a prescribed level of FDR for composite hypotheses $K_{k0}: p_k \le p_0$ vs. any alternative, provided rejection is for large $X_k$ values. This is a very strong guarantee which is not true for the Pool and Berry procedures, where we achieve only approximate FDR control, see \eqref{eq:cond_FDR}.}  Furthermore, by using Proposition \ref{prop:1} and the algorithm given in Section \ref{sec:ES_BH}, we can guarantee that {BH satisfies} TPR$_{\rm Freq} \ge  \beta$, while for Pool and Berry we have a weaker condition, namely, TPR$^\partial_{\rm Freq} \ge  \beta$ ; see Section \ref{sec:comp.beta}.

We consider two settings:
\begin{itemize}
\item Setting A: $p_0=0.15$ and $p_a=0.35$, $\alpha=0.2$ and $\beta=0.7$.
\item Setting B: $p_0=0.15$ and $p_a=0.45$, $\alpha=0.1$ and $\beta=0.8$.
\end{itemize}
The choices of $p_0$ and $p_a$  are taken from \cite{Hyman}, which is a highly-cited basket trial. They write: 
\begin{quote}
 In this study, a response rate of 15\% at week 8 was considered to be low, a response rate of 45\% was considered to be high, and a response rate of 35\% was considered to be low but still desirable and indicative of efficacy.    
\end{quote}
Here $\alpha=0.1$ means that in expectation,  at most 10\% of the rejections (discoveries) will be false. 
An informal interpretation is that if one rejects 10 hypotheses, say, then in expectation at most one of them will be a false discovery. The choice $\beta=0.8$ means that in expectation, 80\% of potential discoveries will indeed be discovered. So, if $K_1=5$, for example, in expectation there will be 4 discoveries.  We consider baskets with $K=4,6,8,10$ arms.

As mentioned above, in this section we compare the BH, Fixed, and Pool. For the latter procedure, we consider two versions. In the first, $\lambda$ is fixed and we optimize the design, i.e., $(r_1,n_1,n_2)$, and in the second we fix the design and optimize $\lambda$. For the first version we consider $\lambda=3$ or $\lambda=5$ and denote the design by Pool $\lambda=3,5$. For the second version we set $(r_1,n_1,n_2)$ to be the optimal design under Fixed and optimize over $\lambda$. This is denoted by Pool $\lambda^*$.

\begin{figure}[h]
	\subfigure[Setting A]{%
		\includegraphics[width=0.5\textwidth]{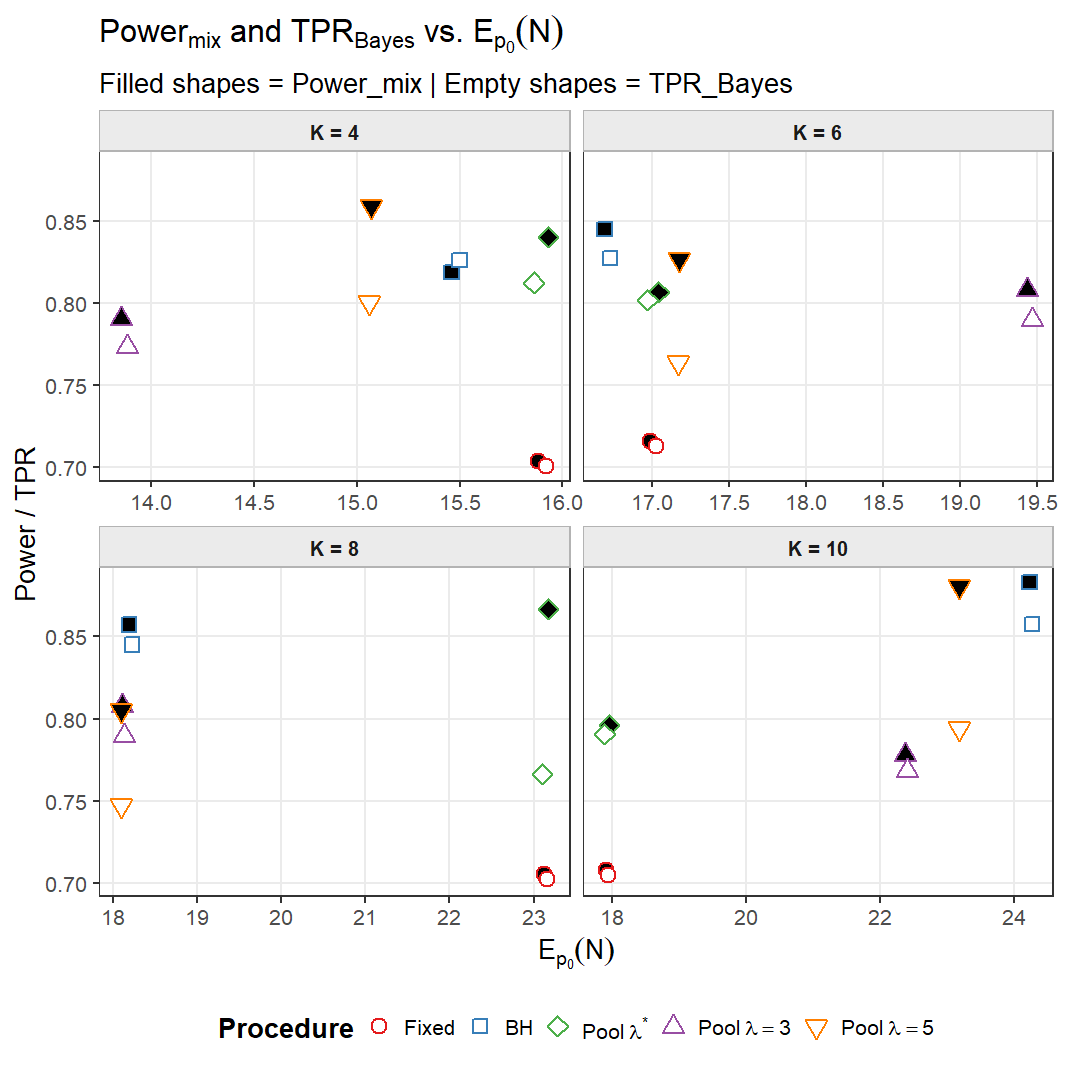}
	}
	\subfigure [Setting B]{%
		\includegraphics[width=0.5\textwidth]{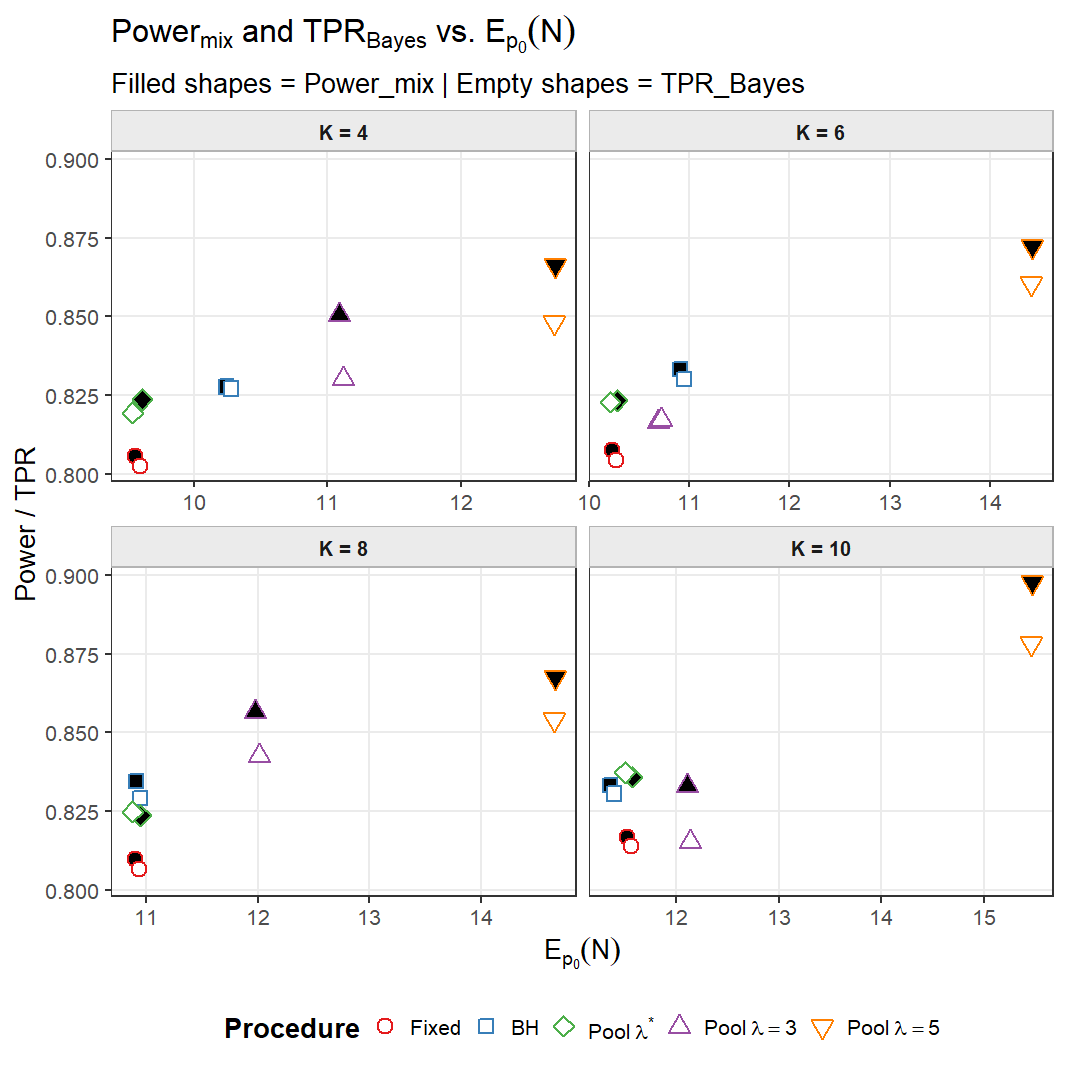}
	}
	\caption{Comparison of mixed power ($\text{Power}_{\text{mix}}$) and Bayesian true positive rate ($\text{TPR}_{\text{Bayes}}$) against the expected sample size per hypothesis ($E_{p_0}(N)$) across varying numbers of baskets $K \in \{4, 6, 8, 10\}$. Filled shapes represent $\text{Power}_{\text{mix}}$, while open (white-filled) shapes denote $\text{TPR}_{\text{Bayes}}$. Geometric shapes correspond to the five procedures: circle (Fixed), square (BH), rhombus (Pool $\lambda^*$), pointing-up triangle (Pool $\lambda=3$), and pointing-down triangle (Pool $\lambda=5$). A slight random jittering was applied to point coordinates to visually separate overlapping shapes.}\label{fig:A_and_B}
\end{figure}

The full results are given in Tables \ref{tab:optimal.A} and \ref{tab:optimal.B} and a visualization of the power and sample size is plotted in Figure \ref{fig:A_and_B}. Notice that we report the result of $\text{TPR}^\partial_{\text{Freq}}$ rather than $\text{TPR}_{\text{Freq}}$, since the latter is difficult to compute. For BH and Fixed we have that $\text{TPR}^\partial_{\text{Freq}}=\text{TPR}_{\text{Freq}}$ by Propositions \ref{prop:1} and \ref{prop:2}. 

In Setting A, the numerical results show a clear tradeoff between power and expected sample size. The Fixed procedure has the smallest or nearly smallest TPR$_{\text{Bayes}}$ and Power$_{mix}$ as there is no information borrowing in this procedure. The BH procedure improves power substantially while keeping the expected sample size per basket low. Thus, relative to Fixed, BH achieves a sizable gain in both Bayesian and mixed power with essentially no sample-size penalty, and in some cases a smaller $E_{p_0}(N)$. In general, the expected sample sizes $E_{p_0}(N)$ are nearly equal for all procedures except for  Pool $\lambda=5$, and therefore the differences between the procedures' power are due to the {different nature of the} procedure{s}. {For Pool with $\lambda=5$, the higher Power$_{\mathrm{mix}}$ is achieved at the cost of a percentage-wise almost equivalent increase in the expected sample size.}

In Setting B, the same qualitative pattern is observed, although all procedures achieve higher power because the alternative corresponds to a larger value of $p$. The Fixed procedure does not incorporate information borrowing and therefore has values of TPR$_{\text{Bayes}}$ and Power$_{\text{mix}}$ that are close to $\beta$. The BH procedure achieves higher power than Fixed for essentially the same expected sample-size range. The empirical-Bayes pooling rules can further increase power, most notably Pool $\lambda=5$, which reaches $\mathrm{TPR}_{{Bayes}}$ up to $0.875$ and $\mathrm{Power}_{{mix}}$ up to $0.899$, but these gains require substantially larger $E_{p_0}(N)$. 

Figure \ref{fig:A_and_B} visualizes the tradeoff of power versus sample size: the most powerful pooled rules tend to lie higher but also farther to the right, whereas BH lies near the lower-sample-size region while maintaining power well above Fixed. 
We conclude that when the goal is to combine high power with low expected sample size, BH is the most attractive procedure among the alternatives considered. A further advantage of BH is that it uses a simple decision rule and is guaranteed to control the FDR and has TPR$_\text{Freq} \ge \beta$, while for the  empirical-Bayes pooling rules the FDR and TPR guarantees are weaker as mentioned above in Section \ref{sec:comp.beta}. 
\begin{table}[htbp]
\centering
\caption{Optimal designs under Setting A. For each $K$, the best procedures under TPR$_{\text{Bayes}}$, Power$_{mix}$ and $E_{p_0}(N)$ are marked by bold font. Here $r/c$ means $r$ for Fixed and $c$ for Pool.
\label{tab:optimal.A}}
\begin{tabular}{l|rrrrrrrcccc}
\hline
Procedure & $K$ & $n$ & $n_1$ & $n_2$ & $r_1$ & $r/c$ & $\lambda$ & TPR$^\partial_{\text{Freq}}$ & TPR$_{\text{Bayes}}$ & Power$_{mix}$ & $E_{p_0}(N)$ \\
\hline
Fixed            & 4  & 24 & 8  & 16 & 1 & 6      & --    & 0.710 & 0.710 & 0.710 & 13.485 \\
BH               & 4  & 23 & 8  & 15 & 1 & --     & --   & 0.701 & \textbf{0.773} & 0.774 & \textbf{13.142} \\
Pool $\lambda^*$ & 4  & 24 & 8  & 16 & 1 & 0.245  & 1.786 & 0.723 & 0.771 & 0.782 & 13.485 \\
Pool $\lambda=3$ & 4  & 23 & 8  & 15 & 1 & 0.252  & 3    & 0.701 & 0.755 & 0.767 & \textbf{13.142} \\
Pool $\lambda=5$ & 4  & 20 & 10 & 10 & 1 & 0.267  & 5     & 0.707 & 0.763 & \textbf{0.843} & 14.557 \\
\hline
Fixed            & 6  & 33 & 7  & 26 & 1 & 8      & --    & 0.703 & 0.703 & 0.703 & 14.369 \\
BH               & 6  & 27 & 8  & 19 & 1 & --     & --   & 0.703 & \textbf{0.780} & 0.780 & 14.514 \\
Pool $\lambda^*$ & 6  & 33 & 7  & 26 & 1 & 0.240  & 1.071 & 0.708 & 0.734 & 0.739 & 14.369 \\
Pool $\lambda=3$ & 6  & 26 & 8  & 18 & 1 & 0.257  & 3    & 0.701 & 0.748 & 0.755 & \textbf{14.171} \\
Pool $\lambda=5$ & 6  & 26 & 13 & 13 & 2 & 0.277  & 5     & 0.703 & 0.751 & \textbf{0.805} & 17.004 \\
\hline
Fixed            & 8  & 31 & 11 & 20 & 2 & 8      & --    & 0.706 & 0.706 & 0.706 & 15.424 \\
BH               & 8  & 30 & 11 & 19 & 2 & --     & --    & 0.704 & \textbf{0.779} & 0.793 & \textbf{15.203} \\
Pool $\lambda^*$ & 8  & 31 & 11 & 20 & 2 & 0.255  & 1.429 & 0.709 & 0.752 & 0.760 & 15.424 \\
Pool $\lambda=3$ & 8  & 31 & 11 & 20 & 2 & 0.274  & 3     & 0.701 & 0.706 & 0.743 & 15.424 \\
Pool $\lambda=5$ & 8  & 27 & 13 & 14 & 2 & 0.272  & 5     & 0.708 & 0.761 & \textbf{0.827} & 17.312 \\
\hline
Fixed            & 10 & 45 & 10 & 35 & 2 & 11     & --    & 0.703 & 0.703 & 0.703 & 16.293 \\
BH               & 10 & 39 & 7  & 32 & 1 & --     & --   & 0.703 & \textbf{0.752} & 0.761 & \textbf{16.069} \\
Pool $\lambda^*$ & 10 & 45 & 10 & 35 & 2 & 0.245  & 1.429 & 0.703 & 0.715 & 0.723 & 16.293 \\
Pool $\lambda=3$ & 10 & 32 & 8  & 24 & 1 & 0.268  & 3    & 0.701 & 0.734 & 0.739 & 16.228 \\
Pool $\lambda=5$ & 10 & 29 & 13 & 16 & 2 & 0.280  & 5     & 0.701 & 0.751 & \textbf{0.798} & 17.929 \\
\hline
\end{tabular}
\end{table}

\begin{table}[htbp]
\centering
\caption{Optimal designs under Setting $B$. For each $K$, the best procedures under TPR$_{\text{Bayes}}$, Power$_{mix}$ and $E_{p_0}(N)$ are marked by bold font. Here $r/c$ means $r$ for Fixed and $c$ for Pool.\label{tab:optimal.B}}
\begin{tabular}{l|rrrrrrrcccc}
\hline
Procedure & $K$ & $n$ & $n_1$ & $n_2$ & $r_1$ & $r/c$ & $\lambda$ & TPR$^\partial_{\text{Freq}}$ & TPR$_{\text{Bayes}}$ & Power$_{mix}$ & $E_{p_0}(N)$\\
\hline
Fixed             & 4  & 22 & 6  & 16 & 1 & 6      & --    & 0.803 & 0.803 & 0.803 & \textbf{9.576} \\
BH                & 4  & 25 & 6  & 19 & 1 & --     & --    & 0.807 & 0.827 & 0.827 & 10.247 \\
Pool $\lambda^*$ & 4  & 22 & 6  & 16 & 1 & 0.275  & 1.071 & 0.803 & 0.817 & 0.826 & \textbf{9.576} \\
Pool $\lambda=3$     & 4  & 17 & 8  & 9  & 1 & 0.322  & 3     & 0.809 & 0.833 & 0.852 & 11.085 \\
Pool $\lambda=5$     & 4  & 25 & 10 & 15 & 2 & 0.326  & 5     & 0.800 & \textbf{0.845} & \textbf{0.867} & 12.697 \\
\hline
Fixed             & 6  & 25 & 6  & 19 & 1 & 7      & --    & 0.805 & 0.805 & 0.805 & \textbf{10.247} \\
BH                & 6  & 28 & 6  & 22 & 1 & --     & --    & 0.810 & 0.830 & 0.832 & 10.917 \\
Pool $\lambda^*$ & 6  & 25 & 6  & 19 & 1 & 0.280  & 0.357 & 0.805 & 0.821 & 0.826 & \textbf{10.247} \\
Pool $\lambda=3$     & 6  & 20 & 7  & 13 & 1 & 0.320  & 3     & 0.800 & 0.820 & 0.818 & 10.684 \\
Pool $\lambda=5$     & 6  & 25 & 13 & 12 & 3 & 0.327  & 5     & 0.803 & \textbf{0.858} & \textbf{0.873} & 14.416 \\
\hline
Fixed             & 8  & 28 & 6  & 22 & 1 & 8      & --    & 0.807 & 0.807 & 0.807 & \textbf{10.917} \\
BH                & 8  & 28 & 6  & 22 & 1 & --     & --    & 0.807 & 0.829 & 0.833 & \textbf{10.917} \\
Pool $\lambda^*$ & 8  & 28 & 6  & 22 & 1 & 0.285  & 0.357 & 0.807 & 0.822 & 0.826 & \textbf{10.917} \\
Pool $\lambda=3$     & 8  & 21 & 10 & 11 & 2 & 0.312  & 3     & 0.803 & 0.845 & 0.858 & 11.978 \\
Pool $\lambda=5$     & 8  & 27 & 13 & 14 & 3 & 0.333  & 5     & 0.804 & \textbf{0.851} & \textbf{0.869} & 14.652 \\
\hline
Fixed             & 10 & 27 & 9  & 18 & 2 & 8      & --    & 0.814 & 0.814 & 0.814 & 11.535 \\
BH                & 10 & 30 & 6  & 24 & 1 & --     & --    & 0.802 & 0.830 & 0.832 & \textbf{11.364} \\
Pool $\lambda^*$ & 10 & 27 & 9  & 18 & 2 & 0.295  & 0.357 & 0.815 & 0.835 & 0.838 & 11.535 \\
Pool $\lambda=3$     & 10 & 25 & 7  & 18 & 1 & 0.332  & 3     & 0.801 & 0.818 & 0.835 & 12.101 \\
Pool $\lambda=5$     & 10 & 21 & 13 & 8  & 2 & 0.326  & 5     & 0.800 & \textbf{0.875} & \textbf{0.899} & 15.464 \\
\hline
\end{tabular}
\end{table}

\clearpage

\subsection{Comparing BH and Berry}\label{sec:BH_vs_HB} 

As mentioned in Section \ref{sec:Berry.comapre}, Berry is computationally too complex to compute and optimize the design. Instead, we fix the optimal design of BH and compute the threshold $t$ that satisfies Condition \eqref{eq:cond_FDR} (up to simulation error). Then we compute $\text{TPR}^\partial_{\text{Freq}}$, $\text{TPR}_{\text{Bayes}}$ and  $\text{Power}_{\text{mix}}$ using Monte Carlo simulations and compare to the corresponding values for BH.

The results are given in Tables \ref{tab:compare_methods} and \ref{tab:compare_methods_2}. We observe that 
TPR$_{\text{Bayes}}$ is higher for Berry but TPR$^\partial_{\text{Freq}}$ is lower. This is expected because Berry's procedure borrows information more strongly than BH, but on the other hand has less power when the $p_k$'s are in the setting where TPR$^\partial_{\text{Freq}}$ is obtained, {i.e.,  when there is a single arm with $p_k=p_a$ and in the rest $p_k=p_0$} (see Proposition \ref{prop:1}) and due to the strong borrowing the hypothesis with $p_k=p_a$ has a small probability of being rejected.  Interestingly, for Power$_{mix}$ Berry obtains lower values. This is because the setting considered for Power$_{mix}$ is quite heterogeneous as it involves three groups, and therefore the information borrowing is weaker. 

%Overall, BH has FDR and TPR guarantees and we recommend it.

\begin{table}[ht]
	\centering
	\caption{Comparing BH and Berry under Setting A.}
	\label{tab:compare_methods}
	\begin{tabular}{l|rrrrrrrr}
		\hline
		Procedure  & $K$ & $n_1$ & $n_2$ & $r_1$ & $t$ & TPR$^\partial_{\text{Freq}}$ & TPR$_{\text{Bayes}}$ & Power$_{mix}$ \\
        \hline
        BH & 4 & 8 & 15 & 1 & -- & 0.701 & 0.773 & 0.774 \\ 
        Berry & 4 & 8 & 15 & 1 & 0.105 & 0.630 & 0.864 & 0.767 \\ 
        \hline
        BH & 6 & 8 & 19 & 1 & -- & 0.703 & 0.780 & 0.780 \\ 
        Berry & 6 & 8 & 19 & 1 & 0.069 & 0.576 & 0.879 & 0.764 \\ 
        \hline
        BH & 8 & 11 & 19 & 2 & -- & 0.704 & 0.779 & 0.793 \\ 
        Berry & 8 & 11 & 19 & 2 & 0.047 & 0.511 & 0.880 & 0.748 \\ 
        \hline
        BH & 10 & 7 & 32 & 1 & -- & 0.703 & 0.752 & 0.761 \\ 
        Berry & 10 & 7 & 32 & 1 & 0.056 & 0.558 & 0.889 & 0.727 \\		
        \hline
	\end{tabular}
\end{table}

\begin{table}[ht]
	\centering
	\caption{Comparing BH and Berry under Setting B.}
	\label{tab:compare_methods_2}
	\begin{tabular}{l|rrrrrrrr}
		\hline
		Procedure & $K$ & $n_1$ & $n_2$ & $r_1$ & $t$ & TPR$^\partial_{\text{Freq}}$ & TPR$_{\text{Bayes}}$ & Power$_{mix}$ \\
		\hline
		BH & 4 & 6 & 19 & 1 & -- & 0.807 & 0.827 & 0.827 \\ 
        Berry & 4 & 6 & 19 & 1 & 0.044 & 0.774 & 0.894 & 0.821 \\ 
        \hline
        BH & 6 & 6 & 22 & 1 & -- & 0.810 & 0.830 & 0.832 \\ 
        Berry & 6 & 6 & 22 & 1 & 0.019 & 0.738 & 0.895 & 0.818 \\ 
        \hline
        BH & 8 & 6 & 22 & 1 & -- & 0.807 & 0.829 & 0.833 \\ 
        Berry & 8 & 6 & 22 & 1 & 0.011 & 0.666 & 0.890 & 0.811 \\ 
        \hline
        BH & 10 & 6 & 24 & 1 & -- & 0.802 & 0.830 & 0.832 \\ 
        Berry & 10 & 6 & 24 & 1 & 0.010 & 0.642 & 0.897 & 0.808 \\
		\hline
	\end{tabular}
\end{table}

\section{Discussion} 
We compared the combination of a multi‑arm Simon‑type design with the BH procedure for basket trials against other natural competitor procedures. Among the procedures examined, BH offers the most favorable overall balance of exact FDR control, guaranteed minimum TPR, expected sample size, computational tractability, especially compared with Bayesian methods.
%and power under configurations that favor cross-basket borrowing.
Moreover, the BH procedure also incorporates information borrowing across arms, which is desirable for basket trials, while maintaining good operating characteristics: FDR and TPR. The latter criteria are particularly suitable for early-phase studies, such as basket trials, which are exploratory in nature, while Phase III trials are confirmatory and may require stricter criteria. In conclusion, we recommend the multi-arm Simon-type design with the BH decision rule proposed in this paper for the design and analysis of basket trials.
An R implementation for computing the optimal BH design is available at \url{https://github.com/davazriel/basketBH}.

\section*{Acknowledgments} We would like to thank Ruth Heller and Thorsten Dickhaus for useful comments and references.

\section*{Declaration on the Use of Artificial Intelligence} Artificial intelligence (AI) tools were used to assist with language editing. In addition, the computational algorithms presented in Sections~A and~C were suggested by the Gemini AI system and subsequently implemented in \texttt{R}. All scientific content, mathematical derivations, computational methods, and final editorial decisions were verified, and approved by the authors, who take full responsibility for the contents of the manuscript.

%\clearpage

\bibliographystyle{plainnat}
\bibliography{refs}

@article{Berry,
  title={Bayesian hierarchical modeling of patient subpopulations: efficient designs of phase II oncology clinical trials},
  author={Berry, Scott M and Broglio, Kristine R and Groshen, Susan and Berry, Donald A},
  journal={Clinical Trials},
  volume={10},
  number={5},
  pages={720--734},
  year={2013},
  publisher={SAGE Publications Sage UK: London, England}
}

@article{Daniells,
  title={A comparison of Bayesian information borrowing methods in basket trials and a novel proposal of modified exchangeability-nonexchangeability method},
  author={Daniells, Libby and Mozgunov, Pavel and Bedding, Alun and Jaki, Thomas},
  journal={Statistics in Medicine},
  volume={42},
  number={24},
  pages={4392--4417},
  year={2023},
  publisher={Wiley Online Library}
}

@article{Hyman,
  title={Vemurafenib in multiple nonmelanoma cancers with BRAF V600 mutations},
  author={Hyman, David M and Puzanov, Igor and Subbiah, Vivek and Faris, Jason E and Chau, Ian and Blay, Jean-Yves and Wolf, J{\"u}rgen and Raje, Noopur S and Diamond, Eli L and Hollebecque, Antoine and others},
  journal={New England Journal of Medicine},
  volume={373},
  number={8},
  pages={726--736},
  year={2015},
  publisher={Mass Medical Soc}
}

@article{Jones,
  title={An adaptive Simon two-stage design for phase 2 studies of targeted therapies},
  author={Jones, Cheryl L and Holmgren, Eric},
  journal={Contemporary clinical trials},
  volume={28},
  number={5},
  pages={654--661},
  year={2007},
  publisher={Elsevier}
}

@article{Parashar,
  title={An optimal stratified Simon two-stage design},
  author={Parashar, Deepak and Bowden, Jack and Starr, Colin and Wernisch, Lorenz and Mander, Adrian},
  journal={Pharmaceutical statistics},
  volume={15},
  number={4},
  pages={333--340},
  year={2016},
  publisher={Wiley Online Library}
}

@article{Pohl2021,
  title={Categories, components, and techniques in a modular construction of basket trials for application and further research},
  author={Pohl, Moritz and Krisam, Johannes and Kieser, Meinhard},
  journal={Biometrical Journal},
  volume={63},
  number={6},
  pages={1159--1184},
  year={2021},
  publisher={Wiley Online Library}
}

@article{Simon1989,
  title={Optimal two-stage designs for phase II clinical trials},
  author={Simon, Richard},
  journal={Controlled clinical trials},
  volume={10},
  number={1},
  pages={1--10},
  year={1989},
  publisher={Elsevier}
}

@article{Thall,
  title={Two-stage selection and testing designs for comparative clinical trials},
  author={Thall, Peter F and Simon, Richard and Ellenberg, Susan S},
  journal={Biometrika},
  volume={75},
  number={2},
  pages={303--310},
  year={1988},
  publisher={Oxford University Press}
}

@article{Benjamini_BH,
  title={Controlling the false discovery rate: a practical and powerful approach to multiple testing},
  author={Benjamini, Yoav and Hochberg, Yosef},
  journal={Journal of the Royal statistical society: series B (Methodological)},
  volume={57},
  number={1},
  pages={289--300},
  year={1995},
  publisher={Wiley Online Library}
}

@article{Zhou,
  title={Optimal two-stage designs for exploratory basket trials},
  author={Zhou, Heng and Liu, Fang and Wu, Cai and Rubin, Eric H and Giranda, Vincent L and Chen, Cong},
  journal={Contemporary Clinical Trials},
  volume={85},
  pages={105807},
  year={2019},
  publisher={Elsevier}
}

@article{preusse2025Dickhaus,
  title={Confidence bounds for the true discovery proportion based on the exact distribution of the number of rejections},
  author={Preusse, Friederike and Vesely, Anna and Dickhaus, Thorsten},
  journal={Annals of the Institute of Statistical Mathematics},
  volume={77},
  number={2},
  pages={191--216},
  year={2025},
  publisher={Springer}
}

@article{finner,
  title={On the false discovery rate and expected type I errors},
  author={Finner, Helmut and Roters, Markus},
  journal={Biometrical Journal},
  volume={43},
  number={8},
  pages={985--1005},
  year={2001},
  publisher={Wiley Online Library}
}

@article{tu2025biomarker,
  title={Biomarker-driven basket trial designs: origins and new methodological developments},
  author={Tu, Yue and Renfro, Lindsay A},
  journal={Journal of Biopharmaceutical Statistics},
  volume={35},
  number={4},
  pages={764--776},
  year={2025},
  publisher={Taylor \& Francis}
}

@article{kasim2023basket,
  title={Basket trials in oncology: a systematic review of practices and methods, comparative analysis of innovative methods, and an appraisal of a missed opportunity},
  author={Kasim, Adetayo and Bean, Nathan and Hendriksen, Sarah Jo and Chen, Tai-Tsang and Zhou, Helen and Psioda, Matthew A},
  journal={Frontiers in oncology},
  volume={13},
  pages={1266286},
  year={2023},
  publisher={Frontiers}
}

@article{kaizer2019basket,
  title={Basket designs: statistical considerations for oncology trials},
  author={Kaizer, Alexander M and Koopmeiners, Joseph S and Kane, Michael J and Roychoudhury, Satrajit and Hong, David S and Hobbs, Brian P},
  journal={JCO precision oncology},
  volume={3},
  pages={1--9},
  year={2019},
  publisher={American Society of Clinical Oncology}
}

@article{kaizer2022bayesian,
  title={Bayesian and frequentist approaches to sequential monitoring for futility in oncology basket trials: A comparison of Simon’s two-stage design and Bayesian predictive probability monitoring with information sharing across baskets},
  author={Kaizer, Alexander and Zabor, Emily and Nie, Lei and Hobbs, Brian},
  journal={PloS one},
  volume={17},
  number={8},
  pages={e0272367},
  year={2022},
  publisher={Public Library of Science, San Francisco, CA USA}
}

@article{he2022efficiency,
  title={Efficiency of a randomized confirmatory basket trial design constrained to control the family wise error rate by indication},
  author={He, Linchen and Ren, Yuru and Chen, Han and Guinn, Daphne and Parashar, Deepak and Chen, Cong and Yuan, Shuai Sammy and Korostyshevskiy, Valeriy and Beckman, Robert A},
  journal={Statistical Methods in Medical Research},
  volume={31},
  number={7},
  pages={1207--1223},
  year={2022},
  publisher={SAGE Publications, Sage UK: London, England}
}

@article{zhou2024bayesian,
  title={Bayesian methods for information borrowing in basket trials: an overview},
  author={Zhou, Tianjian and Ji, Yuan},
  journal={Cancers},
  volume={16},
  number={2},
  pages={251},
  year={2024},
  publisher={MDPI}
}

@article{zabor2022bayesian,
  title={Bayesian basket trial design with false-discovery rate control},
  author={Zabor, Emily C and Kane, Michael J and Roychoudhury, Satrajit and Nie, Lei and Hobbs, Brian P},
  journal={Clinical Trials},
  volume={19},
  number={3},
  pages={297--306},
  year={2022},
  publisher={SAGE Publications, Sage UK: London, England}
}

@article{fujikawa2020bayesian,
  title={A {Bayesian} basket trial design that borrows information
    across strata based on the similarity between the posterior
    distributions of the response probability},
  author={Fujikawa, Kei and Teramukai, Satoshi and Yokota, Isao
    and Daimon, Takashi},
  journal={Biometrical Journal},
  volume={62},
  number={2},
  pages={330--338},
  year={2020},
  publisher={Wiley},
  doi={10.1002/bimj.201800404},
  note={Correction: Biometrical Journal 63(5), 1144--1145 (2021).
    doi: 10.1002/bimj.202170054}
}

@article{baumann2025basket,
  title={A basket trial design based on power priors},
  author={Baumann, Lukas and Sauer, Lukas D and Kieser, Meinhard},
  journal={Statistics in Biopharmaceutical Research},
  volume={17},
  number={3},
  pages={446--456},
  year={2025},
  publisher={Taylor \& Francis}
}

@article{baumann2022monotonicity,
  title={Monotonicity conditions for avoiding counterintuitive decisions in basket trials},
  author={Baumann, Lukas and Krisam, Johannes and Kieser, Meinhard},
  journal={Biometrical Journal},
  volume={64},
  number={5},
  pages={934--947},
  year={2022},
  publisher={Wiley Online Library}
}

@article{zehetmayer2005two,
  title={Two-stage designs for experiments with a large number of hypotheses},
  author={Zehetmayer, Sonja and Bauer, Peter and Posch, Martin},
  journal={Bioinformatics},
  volume={21},
  number={19},
  pages={3771--3777},
  year={2005},
  publisher={Oxford University Press}
}

@article{wason2021controlling,
  title={Controlling type I error rates in multi-arm clinical trials: a case for the false discovery rate},
  author={Wason, James MS and Robertson, David S},
  journal={Pharmaceutical statistics},
  volume={20},
  number={1},
  pages={109--116},
  year={2021},
  publisher={Wiley Online Library}
}

@article{drilon2018efficacy,
  title={Efficacy of larotrectinib in TRK fusion--positive cancers in adults and children},
  author={Drilon, Alexander and Laetsch, Theodore W and Kummar, Shivaani and DuBois, Steven G and Lassen, Ulrik N and Demetri, George D and Nathenson, Michael and Doebele, Robert C and Farago, Anna F and Pappo, Alberto S and others},
  journal={New England Journal of Medicine},
  volume={378},
  number={8},
  pages={731--739},
  year={2018},
  publisher={Mass Medical Soc}
}

\appendix
\section{Computations for BH}

\subsection{Exact Computation of $E(S)$  via Backward Dynamic Programming}\label{sec:ES_BH}

We next present an algorithm proposed by Gemini for computing $E(S)$ and $E(V)$. We have carefully verified its correctness and take full responsibility for the resulting computations and conclusions. 
Related calculations appear in \cite{preusse2025Dickhaus}. The calculation there appears more complex, as it requires the joint distribution of order statistics from two distinct distributions, computed recursively for continuous distributions. In our case, the distributions are discrete.

We consider $K$ hypotheses of which exactly $K_0$ are
true null hypotheses and $K_1=K-K_0$ are true alternative hypotheses. We are now concerned with TPR$_{Freq}^\partial$, and therefore the p-values' distributions $F_0$ and $F_1$ are determined by the values $p_0$ and $p_a$ under the null and alternative, respectively. We assume that the corresponding p-values are 
independent.
The BH procedure at false discovery rate level $\alpha$ rejects the $R$ hypotheses with the smallest p-values, where $R$ is defined as
\begin{equation*}
    R = \max \left\{ k \in \{1, \dots, K\} : P_{(k)} \le c_k \right\},
\end{equation*}
with $c_k = \frac{k}{K}\alpha$, where $P_{(1)} \le \cdots \le P_{(K)}$ are the ordered p-values. If no such $k$ exists, $R=0$. 

A naive computation of the expected number of true discoveries ${E}[S]$ and false discoveries ${E}[V]$ requires evaluating the joint distribution of all order statistics, which scales exponentially with $K$. However, by evaluating the step-up thresholds sequentially in reverse (from $c_K$ down to $c_1$), we can formulate a Markovian backward dynamic programming (DP) algorithm that computes these expectations in $\mathcal{O}(K^4)$.

\subsubsection{State Space and Initialization}
{For a given $ k$,} let $(k_0, k_1)_k$ represent the state where exactly $k_0$ null p-values and $k_1$ alternative p-values are all less than or equal to the threshold $c_k$. We define $Q_k(k_0, k_1)$ as the joint probability of observing this state {and} the event $R \le k$. We perform backward induction, starting with $k=K$.

We initialize the state distribution at the maximum threshold $c_K = \alpha$ and set $E(S) \gets 0$ and $E(V) \gets 0$. Because the p-values are independent, the counts of null and alternative p-values falling below $c_K$ are independent Binomial random variables:
\begin{equation*}
    Q_K(k_0, k_1) = P_\text{B}(k_0; K_0, F_0(c_K)) \times P_\text{B}(k_1; K_1, F_1(c_K)), \quad k_0 \in \{0, \dots, K_0\}, k_1 \in \{0, \dots, K_1\},
\end{equation*}
where $P_\text{B}(\cdot\,; n, p)$ denotes the Binomial$(n,p)$ probability function.

\subsubsection{Backward Recursion}
We iterate backward from $k = K$ down to $1$. At each step $k$, we evaluate the BH stopping condition. Because we proceed in reverse, the first index $k$ for which the total number of  p-values that are $ \le c_k$, $k_0 + k_1$ equals $k$ 
%\yrc{how about to write $=k$ rather than $\ge$?}  
is the final number of rejections $R$. 

\paragraph{$\bf k_0 + k_1 = k$:} For any state $(k_0, k_1){_k}$ such that $k_0 + k_1 = k$, the process terminates, i.e., $R=k$. We increment our expectations by the probability-weighted number of rejections at $k$ and set $Q_k(k_0, k_1)$ to zero for step $k-1$ and on, to prevent it from propagating to smaller thresholds: 
\begin{align*}
    E(S) &\gets E(S) + k_1 \cdot Q_k(k_0, k_1), \\
    E(V) &\gets E(V) + k_0 \cdot Q_k(k_0, k_1), \\
    Q_k(k_0, k_1) &\gets 0.
\end{align*}

\paragraph{$\bf k_0 + k_1 < k$:} For the probability mass that survives (i.e., $k_0 + k_1 < k$), we must transition the state from threshold $c_k$ down to $c_{k-1}$. Given that a p-value is less than or equal to $c_k$, the conditional probability that it is also less than or equal to $c_{k-1}$ is given by:
\begin{equation*}
    p_0^{(k)} = \frac{F_0(c_{k-1})}{F_0(c_k)} \quad \text{and} \quad p_1^{(k)} = \frac{F_1(c_{k-1})}{F_1(c_k)},
\end{equation*}
 where $0/0=0$. The conditional probability of $m_0$ and $m_1$ null and alternative p-values being $\le c_{k-1}$ {and} $R \le k-1$ at step $k-1$ is calculated as:
\begin{equation*}
    Q_{k-1}(m_0, m_1) = \sum_{k_0 = m_0}^{K_0} \sum_{k_1 = m_1}^{K_1} Q_k(k_0, k_1) \cdot P_\text{B}(m_0; k_0, p_0^{(k)}) \cdot P_\text{B}(m_1; k_1, p_1^{(k)}),
\end{equation*}
 where $m_0 \in \{0, \dots, K_0\}, m_1 \in \{0, \dots, K_1\}$.
To achieve computational efficiency, this two-dimensional transition is separated into two sequential one-dimensional transitions.

\subsubsection{Algorithm}
\begin{algorithm}[H]
\caption{Exact Expected Rejections under BH Procedure}
\label{alg:bh_dp}
\begin{algorithmic}[1]
\Require Number of nulls $K_0$, alternatives $K_1$, level $\alpha$, CDFs $F_0, F_1$.
\State $K \gets K_0 + K_1$
\State Initialize $c_k \gets \frac{k}{K}\alpha$ for $k = 0, \dots, K$
\State Initialize expectations $E(S) \gets 0$, $E(V) \gets 0$
\State Initialize matrix $Q$ of size $(K_0+1) \times (K_1+1)$
\For{$k_0 = 0, \dots, K_0$ and $k_1 = 0, \dots, K_1$}
    \State $Q[k_0, k_1] \gets P_\text{B}(k_0; K_0, F_0(c_K)) \times P_\text{B}(k_1; K_1, F_1(c_K))$
\EndFor
\For{$k = K$ down to $1$}
    \State \textbf{// Stopping step}
    \For{all $(k_0, k_1)$ such that $k_0 + k_1 = k$ and $Q[k_0, k_1] > 0$}
        \State $E(S) \gets E(S) + k_1 \times Q[k_0, k_1]$
        \State $E(V) \gets E(V) + k_0 \times Q[k_0, k_1]$
        \State $Q[k_0, k_1] \gets 0$
    \EndFor
    \If{$k = 1$} \textbf{break} \EndIf
    
    \State \textbf{// Transition step}
    \State $q_0 \gets F_0(c_{k-1}) / F_0(c_k)$
    \State $q_1 \gets F_1(c_{k-1}) / F_1(c_k)$
    \State Initialize intermediate matrix $Q_{temp}$ and new matrix $Q_{next}$ with zeros
    
    \For{$k_0 = 0, \dots, K_0$ and $m_0 = 0, \dots, k_0$}
        \State $Q_{temp}[m_0, \cdot] \gets Q_{temp}[m_0, \cdot] + Q[k_0, \cdot] \times P_\text{B}(m_0; k_0, q_0)$
    \EndFor
    \For{$k_1 = 0, \dots, K_1$ and $m_1 = 0, \dots, k_1$}
        \State $Q_{next}[\cdot, m_1] \gets Q_{next}[\cdot, m_1] + Q_{temp}[\cdot, k_1] \times P_\text{B}(m_1; k_1, q_1)$
    \EndFor
    \State $Q \gets Q_{next}$
\EndFor
\State \Return $E(S)$ and $E(V)$
\end{algorithmic}
\end{algorithm}

\subsection{Computation of Power$_{mix}$} \label{sec:mixBH}

 We now extend the exact backward dynamic programming algorithm for the Benjamini-Hochberg (BH) procedure to accommodate three distinct groups of hypotheses. Let the total number of hypotheses be $K = K_0 + K_1 + K_2$, corresponding to three independent groups. The p-values in each group follow cumulative distribution functions (CDFs) denoted by $F_0, F_1$, and $F_2$, respectively. Our goal is to compute the expected number of rejections within each group, denoted as $E(R_0)$, $E(R_1)$, and $E(R_2)$.

\subsection*{State Space Expansion and initialization}
We expand the state space to a three-dimensional tensor. Let $(k_0, k_1, k_2)_k$ represent the state where exactly $k_i$ p-values from group $i$ are less than or equal to the threshold $c_k = \frac{k}{K}\alpha$. As before,  $Q_k(k_0, k_1,k_2)$ is defined as the joint probability of observing this state {and} the event $R \le k$. We perform backward induction, starting with $k=K$.

At the maximum threshold $c_K = \alpha$, the joint distribution initializes as the product of three independent Binomial probabilities:
\begin{equation*}
    Q_K(k_0, k_1, k_2) = \prod_{i=0}^2 P_\text{B}(k_i; K_i, F_i(c_K)),
\end{equation*}
for $k_i \in \{0, \dots, K_i\}$. We set $E(S) \gets 0$ and $E(V) \gets 0$.

\subsection*{Backward Recursion}
We iterate backward from step $k = K$ down to $1$. 

\paragraph{$\bf k_0 + k_1 + k_2 = k$:} If the sum of significant p-values across all three groups meets the step-up condition $k_0 + k_1 + k_2 = k$, the BH procedure terminates with $R=k$ total rejections. We update the expected rejections for each group and absorb the probability mass and set $Q_k(k_0, k_1,k_2)$ to zero:
\begin{align*}
    E(R_0) &\gets E(R_0) + k_0 \cdot Q_k(k_0, k_1, k_2), \\
    E(R_1) &\gets E(R_1) + k_1 \cdot Q_k(k_0, k_1, k_2), \\
    E(R_2) &\gets E(R_2) + k_2 \cdot Q_k(k_0, k_1, k_2), \\
    Q_k(k_0, k_1, k_2) &\gets 0.
\end{align*}

\paragraph{$\bf k_0 + k_1 + k_2 < k$:} 
When $k_0 + k_1 + k_2 < k$: we compute the probability of transition  from threshold $c_k$ down to $c_{k-1}$ using the survival probabilities for each group:
\begin{equation*}
    p_i^{(k)} = \frac{F_i(c_{k-1})}{F_i(c_k)} \quad \text{for } i \in \{0, 1, 2\}.
\end{equation*}
To preserve computational efficiency and avoid an $\mathcal{O}(K_0^2 K_1^2 K_2^2)$ bottleneck, the multi-dimensional transition is factorized into three sequential one-dimensional binomial convolutions. The tensor is sequentially updated through intermediate states:
\begin{align*}
    Q_{temp1}(m_0, k_1, k_2) &= \sum_{k_0=m_0}^{K_0} Q_k(k_0, k_1, k_2) \cdot P_\text{B}(m_0; k_0, p_0^{(k)}), \\
    Q_{temp2}(m_0, m_1, k_2) &= \sum_{k_1=m_1}^{K_1} Q_{temp1}(m_0, k_1, k_2) \cdot P_\text{B}(m_1; k_1, p_1^{(k)}), \\
    Q_{k-1}(m_0, m_1, m_2) &= \sum_{k_2=m_2}^{K_2} Q_{temp2}(m_0, m_1, k_2) \cdot P_\text{B}(m_2; k_2, p_2^{(k)}).
\end{align*}
This sequential factorization reduces the computational complexity at each step to $\mathcal{O}(K_0^2 K_1 K_2 + K_0 K_1^2 K_2 + K_0 K_1 K_2^2)$, ensuring the algorithm remains tractable for practical values of $K$.

\section{Proof of Proposition \ref{prop:2}} \label{sec:proof.prop.2}

We consider a trial with $K$ independent arms, of which $K_1$ pertain to alternative hypotheses. Recall that $V$ denotes the number of false rejections and  $S$ the number of correct rejections. 
% , $V \sim \text{Binomial}(K-K_1, P_{\text{rej}}(p_0))$ and $S \sim \text{Binomial}(K_1, P_{\text{rej}}(p_? ))$, where $P_{\text{rej}}(p)$ is the probability of rejection of a single arm under $p$.
For non-negative integers $v,s$ we have that,
\[
\frac{v}{v+s} I(v+s>0) \le I(v>0),
\]
where we use the convention $0/0=0$. Therefore,
$$\text{FDR}(K_1) = E_{K_1} \left[\frac{V}{V+S}I(V+S>0) \right] \le P_{K_1}(V>0),$$
where we use the index $K_1$ to explicitly denote the dependence on $K_1$.
We have that $H_{k0}: p_k \le p_0$ holds for $K_0=K-K_1$  $p_k$'s, and 
\[
P_{K_1}(V>0) = 1-(1-P_{rej}(p_k))^{K-K_1}, 
\]
where $P_{{rej}}(p)$ is the probability of rejection of a single arm under $p$. It is clearly monotone in $p_k$ and therefore, {setting $p_k=p_0$ for the $K_0$ null $p_k$'s,} gives an upper bound. Therefore,
\[
P_{K_1}(V>0) \le 1-(1-P_{rej}(p_0))^{K-K_1} \le 1-(1-P_{rej}(p_0))^{K}=P_{K_1=0}(V>0)=\text{FDR}(0), 
\]

It follows that the maximum of ${FDR}(K_1)$ is attained at $K_1=0$, i.e., under the global null that $p_k=p_0$ for all $k$, and therefore, FDR control is equivalent to 
\[
\text{FDR}(0) \le \alpha \Longleftrightarrow P_{rej}(p_0)\le \alpha^*:=1-(1-\alpha)^{1/K}.
\] 

Also, under $p_k \ge p_a$ for the $K_1$ false nulls, the minimum TPR is attained at $p_a$, and we have
\begin{equation}\label{eq:const}
\text{TPR}(K_1):=E_{K_1}\left( \frac{S}{K_1}\right)= \frac{K_1 P_{rej}(p_a) }{K_1}=P_{{rej}}(p_a),
\end{equation} 
i.e., it is constant in $K_1$. It follows that the frequentist design is equivalent to 
to a single arm design with $\alpha^*=1-(1-\alpha)^{1/K}$ {for each arm}, and the power constraint is the same as in the single arm setting.
\qed

\section{Computation of $P(\hat{p}_k >c)$ under the Pool procedure} \label{sec:comp.p_k}

To compute $P(\hat{p}_k >c)$ under the Beta-binomial empirical Bayes procedure we calculate the exact joint distribution of the test statistic using convolutions via the discrete Fast Fourier Transform (FFT). For a given target basket $k$, the decision rule rejects the null hypothesis if the shrinkage estimator $\hat{p}_k > c_\lambda$, where $\hat{p}_k = (\lambda \bar{p} + X_k) / (\lambda + N_k)$ and $\bar{p} = \frac{1}{K}\sum_{j=1}^K (X_j/N_j)$, where $\lambda$ is constant.

Because the baskets are independent conditional on their true $p_k$ values, the pooled average $\bar{p}$ is a scaled sum of independent discrete random variables. Under the Simon two-stage design, the sample size $N_j$ is random, taking the value $n_1$ if the trial terminates at the interim analysis ($X_{j1} \le r_1$), or $n_1 + n_2$ if it proceeds to the second stage. To compute exact probabilities using the FFT, we first map the support of the observed proportions $Y_j = X_j/N_j$ onto a common integer grid. We multiply each proportion by the least common denominator $L = n_1(n_1 + n_2)$, yielding the integer-scaled variable $W_j = L \cdot Y_j$.

The probability mass function (PMF) of $W_j$ for a basket with true response rate $p$ is evaluated from the binomial distributions dictated by the two-stage design:
\begin{itemize}
	\item For early termination ($N_j = n_1$), $W_j = x_{j1}(n_1 + n_2)$ occurs with probability $P_\text{B}(x_{j1}; n_1, p)$, where $P_\text{B}(\cdot\,; n, p)$ denotes the Binomial$(n,p)$ probability function.
	\item For stage two continuation ($N_j = n_1 + n_2$), $W_j = (x_{j1} + x_{j2})n_1$ occurs with probability $P_\text{B}(x_{j1}; n_1, p) \times P_\text{B}(x_{j2}; n_2, p)$. Note that $W_j$ can obtain the same value in several different ways.
\end{itemize}

To calculate $P(\hat{p}_k >c)$ for a basket $k$ with the true $p_k = p_a$, we must evaluate the distribution of the sum of the integer-scaled proportions from the remaining $K-1$ baskets, denoted $W_{(-k)} = \sum_{j \neq k} W_j$. Suppose the trial consists of $K_1$ active baskets with rate $p_a$ and $K_0 = K - K_1$ null baskets with rate $p_0$. 

The exact PMF of $W_{(-k)}$ is the convolution of the individual PMFs of these $K-1$ baskets. This can be efficiently computed via the Fourier Transform. We zero-pad the individual PMFs to length $M = K \cdot L + 1$ to prevent circular aliasing and apply the discrete FFT, denoted $\mathcal{F}$. The PMF of the sum, $g_{(-k)}(w)$, is then obtained via the inverse FFT:

$$g_{(-k)} = \mathcal{F}^{-1} \left[ \Big(\mathcal{F}\{g(\cdot; p_a)\}\Big)^{K_1 - 1} \odot \Big(\mathcal{F}\{g(\cdot; p_0)\}\Big)^{K_0} \right]$$
where $\odot$ denotes element-wise multiplication.

Finally, $P(\hat{p}_k >c)$ is calculated by taking the expectation over the possible outcomes of basket $k$ itself. For every valid realization of $(x_k, n_k)$ and corresponding scaled weight $w_k$ (i.e., $w_k=L x_k/n_k$), we substitute $\bar{p} = (W_{(-k)} + w_k) / (K \cdot L)$ into the shrinkage estimator. The power is the sum of the joint probabilities where the condition is met
$$P(\hat{p}_k >c) = \sum_{x_k, n_k} P_{p_a}(X_k = x_k, N_k = n_k) \sum_{w_{(-k)}} g_{(-k)}(w) \cdot \mathbb{I}\left( \frac{\lambda \frac{w_{(-k)} + w_k}{K \cdot L} + x_k}{\lambda + n_k} > c\right).$$

\end{document}